\documentclass[11pt,a4paper]{article}
\usepackage[margin=24mm]{geometry}
\usepackage{amsmath,amssymb,amsfonts,booktabs,graphicx,mathtools}
\usepackage[numbers,sort&compress]{natbib}
\usepackage[colorlinks=true,linkcolor=blue,citecolor=blue,urlcolor=blue]{hyperref}
\usepackage{orcidlink}
\hypersetup{pdfauthor={Mohammad Reza Alipour},pdftitle={Strong cosmic censorship and the Aretakis instability in Einstein\textendash{}ModMax\textendash{}de Sitter black holes}}
\numberwithin{equation}{section}
\allowdisplaybreaks
\title{\textbf{Strong cosmic censorship and the Aretakis instability in Einstein--ModMax--de Sitter black holes}}
\author{Mohammad Reza Alipour\,\orcidlink{0000-0001-8074-7865}\thanks{E-mail: \href{mailto:mohamad.alipour.1994@gmail.com}{mohamad.alipour.1994@gmail.com}; \href{mailto:mr.alipour@stu.umz.ac.ir}{mr.alipour@stu.umz.ac.ir}}\\[0.8em]
\parbox{0.94\textwidth}{\centering\small
School of Physics, Damghan University, P.~O.~Box 3671641167, Damghan, Iran\\[0.3em]
Department of Physics, Faculty of Basic Sciences, University of Mazandaran, P.~O.~Box~\mbox{47416-95447}, Babolsar, Iran\\[0.3em]
Center for Theoretical Physics, Khazar University, 41 Mehseti Street, Baku, AZ1096, Azerbaijan}}
\date{}
\makeatletter
\renewcommand{\@fnsymbol}[1]{\ensuremath{\ast}}
\makeatother
\begin{document}
\maketitle
\begin{abstract}
In Einstein--ModMax--de Sitter gravity, radiation outside a charged black hole can decay arbitrarily slowly while the blueshift at the Cauchy horizon remains fixed. We study the implications for strong cosmic censorship by varying the ModMax coupling at fixed mass, screened charge and cosmological constant. This changes the magnetic response without altering the background geometry. For each fixed radiative axial multipole, we identify a purely damped mode of the coupled gravitational and electromagnetic perturbations. Its decay rate falls exponentially at strong coupling. We prove that this mode has a nonzero blueshifted component at the Cauchy horizon. On any fixed charged subextremal background, sufficiently strong coupling therefore precludes a joint finite-energy extension of the linearized fields for generic smooth, compactly supported radiative data. At cold extremality, where the Cauchy and event horizons coincide, we derive the critical coupling at which an Aretakis charge is conserved. Above this threshold, low-frequency matching predicts that the tidal curvature perturbation measured by radial infallers grows as a power of the advanced time at which they cross the horizon. Time-domain evolutions reproduce both the predicted exponent and amplitude, even for a purely electromagnetic pulse initially supported away from the horizon.
\end{abstract}
\vspace{0.5em}
Classical Theories of Gravity, Electromagnetic Duality
\clearpage
\tableofcontents
\clearpage

\section{Introduction}\label{sec:intro}
The geometry of a charged de Sitter black hole fixes the blueshift at its Cauchy horizon. The radiation that reaches this horizon, however, depends on how the gravitational and electromagnetic fields interact outside the black hole. Einstein--ModMax theory allows us to vary this interaction while keeping the metric fixed. We use this freedom to ask whether changing the electromagnetic response can obstruct finite-energy extension across the Cauchy horizon and, at exact extremality, whether it can produce growing tidal curvature at the event horizon.

Strong cosmic censorship concerns the extent to which initial data determine the subsequent evolution. In the weak formulation associated with Christodoulou \cite{Christodoulou}, the regularity of the connection and the local energy of matter are central to this question. Our linear criterion requires a metric perturbation in $H^1_{\rm loc}$ in a regular gauge and a perturbed electromagnetic field strength in $L^2_{\rm loc}$. For a subextremal black hole, the competition between exterior decay and interior blueshift is measured for each radiative mode $e^{-i\omega t}$ by \cite{Cardoso,HintzVasy,Dias}
\begin{equation}
\beta_\omega=\frac{-\operatorname{Im}\omega}{\kappa_-},
\label{eq:beta}
\end{equation}
where $\kappa_-$ is the magnitude of the inner-horizon surface gravity. In a regular outgoing chart the nonsmooth branch behaves as $(r-r_-)^{i\omega/\kappa_-}$. If its coefficient is nonzero, the squared transverse derivative of a nonzero-frequency mode has a divergent radial integral for $\beta_\omega\leq1/2$.

For a mode-stable system the radiative spectral gap $\alpha=\inf_{\omega\ne0}(-\operatorname{Im}\omega)$ defines $\beta=\alpha/\kappa_-$. Near extremality, coupled gravitational and electromagnetic perturbations of Reissner--Nordstr\"om--de Sitter black holes can have high regularity at the Cauchy horizon for smooth initial data \cite{Dias}. The outcome depends on the background and the fields allowed to fluctuate. Rotation changes the decay problem \cite{KerrSCC}, and a charged scalar introduces additional modes \cite{ChargedScalar}. In the large-charge regime, Sadeghi, Alipour and Noori Gashti \cite{SadeghiAlipour2023} examined the relation between scalar decay and the weak gravity conjecture under restrictions on the background charge. Scalar probes of Born--Infeld and logarithmic electrodynamics also reveal how changes in the geometry affect the censorship criterion \cite{Born,Log}.

ModMax electrodynamics preserves conformal symmetry and electric--magnetic duality \cite{ModMax}. Its static electric solution has a Reissner--Nordstr\"om charge term $q^2/r^2$, with $q=Qe^{-\gamma/2}$ \cite{MMgravity}. Holding the screened charge $q$ fixed as the coupling $\gamma$ varies therefore requires changing the conserved electric flux $Q$. At fixed mass and cosmological constant, all horizon radii and surface gravities remain unchanged.

This degeneracy matters when interpreting test-field spectra and optical observations \cite{Siahaan,MMtest,Pantig}. Xamidov et al.~\cite{Xamidov2026} used EHT shadow measurements together with mass and distance estimates, including those from GRAVITY, to constrain ModMax parameters. In their asymptotically flat model the shadow diameter computed from background null geodesics depends on $Q$ and $\gamma$ only through $Q^2e^{-\gamma}$, so the diameter alone cannot determine them separately. The optical characteristics of the nonlinear field itself can depend on polarization \cite{Optics}.

The coupled perturbations probe the second variation of the electromagnetic action. General equations for electric and magnetic backgrounds \cite{DaghighGreen,Nomura} provide a framework for studying frequency shifts \cite{NLEDQNM} and coupled scattering in nonlinear electrodynamics \cite{Pradhan}. In the electric ModMax solution the angular magnetic energy of an axial perturbation is suppressed by $e^{-2\gamma}$. In the formal limit in which this term vanishes, the radial operator admits a bounded static solution. At large finite coupling it becomes a slowly damped pole that sets the spectral gap for each fixed axial multipole $\ell\geq2$.

An exterior pole can disappear from the singular branch through a zero of the interior transmission coefficient, as occurs for rotating BTZ black holes \cite{BTZ}. We exclude this cancellation for the slow ModMax pole by a signed Wronskian identity. A single generically excited, transmitted pole with $\beta_\omega<1/2$ suffices for the linear obstruction. This argument applies at sufficiently large coupling on each fixed subextremal geometry. The required coupling need not remain bounded as the inner and event horizons approach one another.

At exact cold extremality the two horizons coincide and $\kappa_-=0$, so \eqref{eq:beta} no longer defines a regularity test. Aretakis showed that transverse derivatives of scalar perturbations can fail to decay or grow along a degenerate event horizon \cite{Aretakis}. Lucietti et al.~\cite{LMRT} established related instabilities for coupled gravitational and electromagnetic perturbations of extreme Reissner--Nordstr\"om. Near-horizon scaling relates the order of the growing derivative to the conformal weight of the perturbation \cite{KK,GZ}. Here the ModMax coupling changes that weight at fixed geometry. We derive a conserved combination of horizon derivatives at a critical coupling and reconstruct the angular tidal curvature measured by radial infallers. Above the critical coupling, low-frequency matching and time evolution indicate that even an electromagnetic pulse initially supported away from the horizon can produce a growing tidal response for successively later observers.

Sections~\ref{sec:model}--\ref{sec:transfer} derive the coupled equations, the damping law and the transmission identity. Section~\ref{sec:regularity} establishes the finite-energy obstruction and extends it to dyonic backgrounds. Sections~\ref{sec:spectra} and \ref{sec:families} examine the spectrum and its limiting regimes. Section~\ref{sec:aretakis} tests the extremal tidal prediction against time evolution. Appendix~\ref{app:profile} identifies a wider class of electromagnetic responses that give rise to the slow pole.

\section{Einstein--ModMax theory and its radiative degrees of freedom}\label{sec:model}
We work in four dimensions with $G=c=1$, signature $(-+++)$ and time dependence $e^{-i\omega t}$. The Einstein--ModMax action is \cite{ModMax,MMgravity}
\begin{equation}
I=\frac{1}{16\pi}\int d^4x\sqrt{-g}\left[R-2\Lambda+4\mathcal L(S,P)\right],\qquad
\mathcal L=S\cosh\gamma+\sqrt{S^2+P^2}\sinh\gamma,
\end{equation}
where $S=-F_{\mu\nu}F^{\mu\nu}/4$ and $P=-F_{\mu\nu}{}^\star F^{\mu\nu}/4$. We take $\Lambda>0$ and finite $\gamma\ge0$. On a purely electric background, $P=0$ and $S>0$, so $\mathcal L=e^\gamma S$. The electromagnetic equation then reduces to $\partial_r(r^2 e^\gamma F_{tr})=0$. Choosing the orientation for which $Q>0$, we obtain $F_{tr}=Qe^{-\gamma}/r^2$. Charge reversal changes only the relative sign of the two perturbation amplitudes.

For $ds^2=-fdt^2+dr^2/f+r^2d\Omega_2^2$, the radial Einstein equation reads $(rf)'=1-\Lambda r^2-Q^2 e^{-\gamma}/r^2$. Its integral defines the mass parameter $M$. We use
\begin{equation}
f=1-\frac{2M}{r}+\frac{q^2}{r^2}-\frac{\Lambda r^2}{3},\quad q=Qe^{-\gamma/2},\quad \epsilon=e^{-2\gamma},\quad \kappa_i=\tfrac12|f'(r_i)|.
\end{equation}
Here $Q$ is the conserved electric displacement flux in the usual $4\pi$ normalization. Holding $M,q,\Lambda$ fixed while varying $\gamma$ leaves the geometry unchanged and requires $Q=qe^{\gamma/2}$. The perturbations depend separately on $q$ and $\epsilon$. We use large $\gamma$ to study this dependence. Any application to laboratory electromagnetism would also have to account for birefringence constraints \cite{Optics}.

Until we take the extremal limit, we assume three simple positive horizons $r_-<r_+<r_c$. Since the quartic $r^2f$ has no cubic term, its fourth root is $-(r_-+r_++r_c)$ and
\begin{equation}
r^2 f(r)=-\frac{\Lambda}{3}(r-r_-)(r-r_+)(r-r_c)(r+r_-+r_++r_c).
\label{eq:factor}
\end{equation}
Thus the three radii determine $M,q^2,\Lambda$. We specify the shape of the geometry by $y=r_+/r_c$ and $z=r_-/r_+$, both in $(0,1)$, and choose one radius as the unit of length.

\subsection{Constitutive response and parity}
The electric background probes $\mathcal L$ only along $P=0$. A magnetic perturbation can move the field away from this line. To isolate the resulting change in the action, rescale the field by $\widehat F=e^{\gamma/2}F$. In these variables $\widehat S_0=q^2/(2r^4)$ and $\widehat P_0=0$. Expanding the square root about this background gives
\begin{equation}
\mathcal L=\widehat S+
\frac{1-\epsilon}{4\widehat S_0}(\delta\widehat P)^2+
O(\delta^3).
\label{eq:constitutive}
\end{equation}
The first term includes the full Maxwell variation of both the field and the metric. In the original variables, with $S_0=e^{-\gamma}\widehat S_0$, the background derivatives are
\begin{equation}
\mathcal L_S=e^\gamma,\quad \mathcal L_P=\mathcal L_{SS}=\mathcal L_{SP}=0,
\qquad \mathcal L_{PP}=\frac{\sinh\gamma}{S_0}.
\end{equation}
The expansion requires a nonzero background field. In particular, setting $q=0$ in the perturbation equations would not justify linearizing ModMax theory at the origin of the invariant plane.

In a local orthonormal frame with radial electric field $\widehat E_0$, one has $(\delta\widehat P)^2=\widehat E_0^2(\delta\widehat B_r)^2$ and $\widehat E_0^2=2\widehat S_0$. Equation~\eqref{eq:constitutive} therefore changes the coefficient of $(\delta\widehat B_r)^2$ from $-1/2$ to $-\epsilon/2$. Only the axial electromagnetic harmonic carries this radial magnetic perturbation. For a polar perturbation $\delta\widehat P=0$, so the polar quadratic action coincides with that of Einstein--Maxwell theory at charge $q$.

The two electromagnetic polarizations have local dispersion relations \cite{ModMax,Optics}
\[
 \omega_{\rm loc}^2=k_r^2+k_\perp^2,\qquad
 \omega_{\rm loc}^2=k_r^2+\epsilon k_\perp^2 .
\]
Both propagate at unit speed in the radial direction. Up to a regular conformal factor, the second characteristic metric is $-fdt^2+dr^2/f+\epsilon^{-1}r^2d\Omega_2^2$. Its horizons and surface gravities agree with those of the background for the same normalization of $\partial_t$. Thus the angular response can change exterior decay while the blueshift scale $\kappa_-$ in \eqref{eq:beta} stays fixed. We use $\epsilon=0$ only as a limit of the radial operator, since the angular part of the second dispersion relation degenerates there.

\subsection{Coupled perturbation equations}
For $\ell\ge2$ let $j=\ell(\ell+1)$, $a=j-2$ and $dx/dr=1/f$. Write $\Psi=(\psi_g,\psi_e)^T$ for the gravitational and electromagnetic axial amplitudes in the symmetric normalization of appendix~\ref{app:master}. Eliminating the metric constraint in the quadratic action gives
\begin{equation}\label{eq:master}
H_\epsilon\Psi=\omega^2\Psi,\qquad H_\epsilon=-\partial_x^2+V_\epsilon,\qquad V_\epsilon=\frac{f}{r^2}
\begin{pmatrix}j-6M/r+4q^2/r^2&-2q\sqrt a/r\\-2q\sqrt a/r&\epsilon j+4q^2/r^2\end{pmatrix}.
\end{equation}
We denote the dimensionless matrix multiplying $f/r^2$ by $B(r)$. Reversing the sign of one amplitude reverses both off-diagonal entries. The term $4q^2/r^2$ in $B_{22}$ comes from the metric constraint. Only the angular term $\epsilon j$ changes with the coupling at fixed geometry. For $\omega\ne0$, substitution into the electric perturbation equations (49)--(50) of \cite{DaghighGreen} gives the same system. The action derivation involves no division by $\omega$, which allows us to study the static limit directly.

At $\ell=1$ the axial metric constraint fixes an integration constant associated with angular momentum. With this variation set to zero, the electromagnetic dipole obeys a single wave equation with potential $f(2\epsilon+4q^2/r^2)/r^2$. There is no radiative axial monopole. We exclude stationary changes of the black-hole parameters.

A constant rotation decouples the Maxwell system. To see why this fails at nonzero coupling, take two distinct radii $r$ and $s$. Their matrices obey
\[
 [B(r),B(s)]_{12}
 =2q\sqrt a\,j(1-\epsilon)(r^{-1}-s^{-1}).
\]
For $\epsilon=1$ the commutator vanishes and the two eigenpotentials are
\begin{equation}
V_\pm=\frac f{r^2}\left[j-\frac{3M}{r}+\frac{4q^2}{r^2}
\pm \frac{\sqrt{9M^2+4q^2a}}{r}\right],
\label{eq:maxwell}
\end{equation}
which are isospectral to their polar partners under the de Sitter radiation conditions \cite{Dias}.

\subsection{Exterior positivity and the zero-frequency limit}\label{sec:zero}
The gravitational diagonal in \eqref{eq:master} obscures the sign of the exterior energy. Set $S_d=\mathrm{diag}(f/r,0)$ and $D=\partial_x+S_d$. Writing $H_\epsilon=D^\dagger D+\widetilde V_\epsilon$ gives $\widetilde V_\epsilon=V_\epsilon+\partial_x S_d-S_d^2$. Using $rf'-2f=-2+6M/r-4q^2/r^2$, we find
\begin{equation}
\widetilde V_\epsilon=\frac{f}{r^2}\begin{pmatrix} a&-2q\sqrt a/r\\-2q\sqrt a/r&\epsilon j+4q^2/r^2\end{pmatrix}.
\end{equation}
For a smooth compactly supported two-component field $v$, integration by parts now yields
\begin{equation}
\langle v,H_\epsilon v\rangle
=\int_{\mathbb R}\left[|Dv|^2+\frac f{r^2}
\left|\sqrt a\,v_g-\frac{2q}{r}v_e\right|^2+
\frac{\epsilon j f}{r^2}|v_e|^2\right]dx.
\label{eq:energy}
\end{equation}
The matrix in $\widetilde V_\epsilon$ has determinant $\epsilon ja$ and positive first diagonal entry. For $\epsilon>0$ the form is strictly positive on nonzero compactly supported fields. A growing mode satisfying the radiation conditions would decay exponentially at both ends of the tortoise coordinate. Applying \eqref{eq:energy} to this mode would force $\omega^2$ to be real and nonnegative, which is incompatible with $\operatorname{Im}\omega>0$. The dipole potential is positive in the exterior, and polar mode stability follows from the Einstein--Maxwell result \cite{KodamaIshibashi}.

The same identity determines all bounded static solutions. At either simple horizon the potential decays exponentially in $|x|$. For bounded $v$ the equation $v''=V_\epsilon v$, with derivatives here taken in $x$, implies that $v'$ has a finite limit at each end. Boundedness forces both limits to vanish. Since $S_d$ also tends to zero, the boundary term $v^\dagger Dv$ vanishes when we integrate over the full exterior. For $\epsilon>0$ only the trivial bounded static solution remains. At $\epsilon=0$ the surviving squares require $Dv=0$ and $\sqrt a\,v_g=2qv_e/r$. Hence $v_e$ is constant, and setting it to unity gives
\begin{equation}
u_0(r)=\begin{pmatrix}2q/(r\sqrt a)\\1\end{pmatrix},\qquad Du_0=0,\qquad\widetilde V_0u_0=0.\label{zero}
\end{equation}
This solution approaches nonzero constants at both ends and lies outside $L^2(dx)$. It is a zero-frequency resonance for each fixed axial harmonic. Direct substitution into \eqref{eq:master} also verifies the static equation between the event and Cauchy horizons.

\section{The slow axial mode at strong coupling}\label{sec:slow}
At fixed geometry and fixed $\ell\ge2$, the bounded solution \eqref{zero} determines how slowly the axial perturbations decay as $\epsilon\to0^+$. The relevant boundary conditions are
\begin{equation}
\Psi\sim e^{-i\omega x}u_L,\quad x\to-\infty,
\qquad \Psi\sim e^{i\omega x}u_R,\quad x\to+\infty,
\label{eq:bc}
\end{equation}
with independent amplitudes for waves entering the event horizon and leaving through the cosmological horizon. At $\epsilon=\omega=0$, $u_0$ tends to nonzero constants $u_+=u_0(r_+)$ and $u_c=u_0(r_c)$. Its spatial $L^2$ norm therefore diverges. We can nevertheless compute the shift in frequency by varying the two horizon solutions separately.

Write $\lambda=i\omega$ and let $J_L$ and $J_R$ be the Jost matrices normalized as in \eqref{eq:bc} with unit matrix amplitudes. Both depend holomorphically on $(\lambda,\epsilon)$ near the origin (appendix~\ref{app:residue}). The matrix $\mathcal M$ in \eqref{eq:matching} measures the difference in the values and first derivatives of the two solutions at $x_m$. At the origin, $J_Lu_+=J_Ru_c=u_0$. By uniqueness of the bounded solution, $\mathcal M_0=\mathcal M(0,0)$ has rank three and its kernel is spanned by $p=(u_+^T,u_c^T)^T$. The row
\[
 b^T=(-u_0'{}^T,u_0^T)\big|_{x_m}
\]
annihilates $\mathcal M_0$. Indeed, the Wronskian of $u_0$ with each column solution is constant and vanishes at the horizon where that solution is bounded. Here primes denote $x$ derivatives.

Vary $(\lambda,\epsilon)$ in an arbitrary direction $(\delta\lambda,\delta\epsilon)$ at the origin, keeping $p$ fixed. Let $w_L=\delta J_L\,u_+$ and $w_R=\delta J_R\,u_c$. Since the spectral term is quadratic in frequency, either variation satisfies
\begin{equation}
H_0w=-\delta\epsilon\,V_1u_0,\qquad
(u_0^Tw'-u_0'{}^Tw)'=\delta\epsilon\,u_0^TV_1u_0 ,
\label{eq:identity}
\end{equation}
where $V_1=(fj/r^2)\mathrm{diag}(0,1)$. Differentiating the horizon factors gives $w_L'(-\infty)=-\delta\lambda\,u_+$ and $w_R'(+\infty)=\delta\lambda\,u_c$. The product $u_0'{}^Tw$ vanishes at each corresponding endpoint because $u_0'$ decays exponentially while $w$ grows at most linearly. Integrating from each horizon to $x_m$ and subtracting the right Wronskian from the left gives
\[
 b^T(\delta\mathcal M)p=-S\,\delta\lambda+N_{\mathrm{ext}}\,\delta\epsilon,
 \qquad S=\|u_+\|^2+\|u_c\|^2,
\]
where the second component of $u_0$ is unity and $f\,dx=dr$, so that
\begin{equation}
 N_{\mathrm{ext}}=\int_{-\infty}^{\infty}u_0^TV_1u_0\,dx
 =j\int_{r_+}^{r_c}\frac{dr}{r^2}
 =j\left(\frac1{r_+}-\frac1{r_c}\right).
\end{equation}

Since $\mathcal M_0$ has rank three, its adjugate is a nonzero multiple of $p b^T$. Thus $S>0$ implies $\partial_\lambda\det\mathcal M(0,0)\ne0$. The implicit function theorem now gives a unique local branch of simple zeros with $d\lambda/d\epsilon|_0=N_{\mathrm{ext}}/S$. For real $\epsilon$, complex conjugation in $\lambda$ preserves the matching conditions, so uniqueness keeps $\lambda$ real. The resulting pole has frequency
\begin{equation}
\omega=-i C_\ell\epsilon+O(\epsilon^2),\quad C_\ell=\frac{j(1/r_+-1/r_c)}{2+\frac{4q^2}{a}(r_+^{-2}+r_c^{-2})}>0.\label{slope}
\end{equation}
The angular term in the electromagnetic equation supplies the positive shift in $\lambda$. The gravitational component of $u_0$ increases the horizon norm at both ends and hence reduces the damping rate. The coefficient $C_\ell$ has units of inverse length. At fixed geometry its numerator grows with $j$, while the charge-dependent part of the denominator decreases as $1/(j-2)$. The quadrupole therefore has the smallest leading coefficient.

\begin{figure}[tb]
\centering\includegraphics[width=\linewidth]{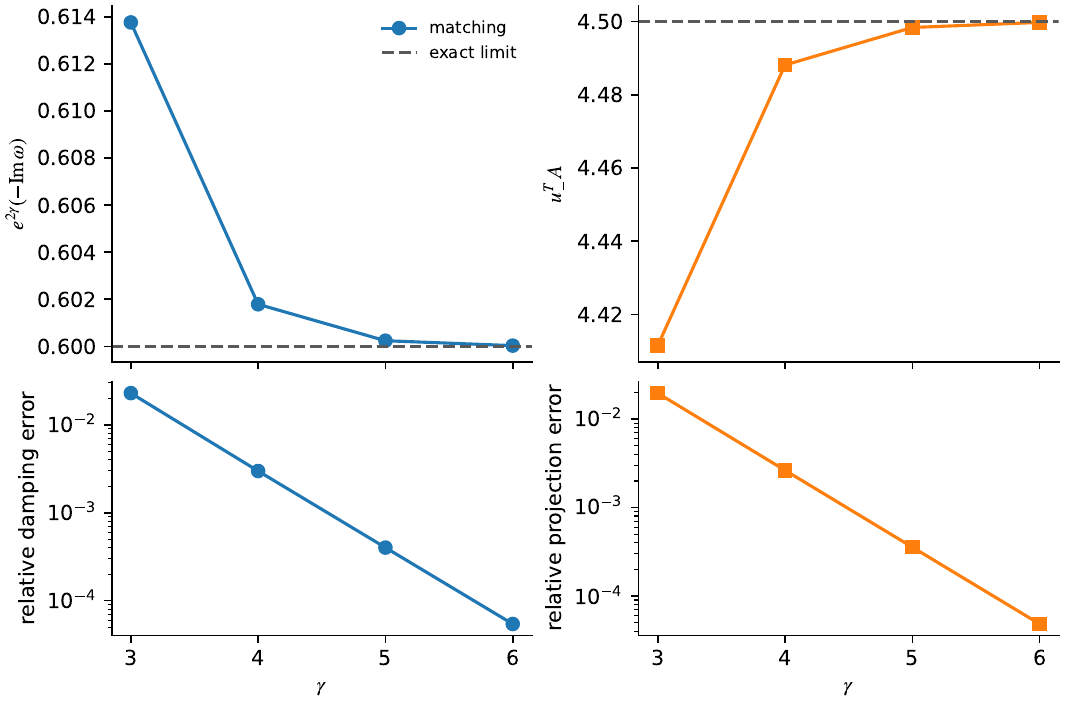}
\caption{Fixed-geometry strong-coupling tests for $(r_-,r_+,r_c)=(1,2,4)$ and $\ell=2$. Left: the rescaled damping approaches $C_2=3/5$. Right: the projected Cauchy-horizon transmission approaches the exact limiting value $9/2$ derived in section~\ref{sec:transfer}. The two finite-coupling quantities were obtained from separate exterior and interior matching problems. The lower panels show relative deviations from their exact limiting values on a logarithmic scale.}
\label{fig:limit}
\end{figure}

\paragraph{Isolation of the slow pole.}
For each fixed $\ell\ge2$ there are $\eta_\ell>0$ and $\epsilon_\ell>0$ such that this is the only axial frequency in $\mathrm{Im}\,\omega\ge-\eta_\ell$ for $0<\epsilon<\epsilon_\ell$. To see this, first set $\epsilon=0$. For real $\omega\ne0$, conservation of $\mathrm{Im}(\Psi^\dagger\partial_x\Psi)$ would give
\[
 -\omega\|u_L\|^2=\omega\|u_R\|^2 .
\]
Both amplitudes must vanish, ruling out a nontrivial solution. The energy identity \eqref{eq:energy} excludes poles in the upper half-plane for all $0\le\epsilon\le1$.

To exclude other poles approaching the real axis, choose a strip $|\mathrm{Im}\,\omega|\le\eta<\min(\kappa_+,\kappa_c)$. The large-frequency estimates in appendix~\ref{app:residue} are uniform in $0\le\epsilon\le1$ since both terms in $V_0+\epsilon V_1$ obey the same exponential bounds at the horizons. Thus the matching Wronskian divided by $2i\omega$ is invertible throughout the strip for sufficiently large $|\mathrm{Re}\,\omega|$. On the remaining compact real interval, excluding a small open disk around zero, $|\det\mathcal M|$ has a positive minimum at $\epsilon=0$. By continuity it stays bounded away from zero in a sufficiently narrow strip outside the disk for small $\epsilon$. Within the disk the simple zero found above is the only one, and it lies in this narrower strip for sufficiently small $\epsilon$.

It follows that the axial spectral gap at fixed $\ell$ is $i\omega_{\rm slow}$. For any finite set $2\le\ell\le L$, the ordering in \eqref{slope} selects the quadrupole at sufficiently strong coupling. Neither the strip width nor the coupling threshold has been shown to be uniform as $L\to\infty$ or as two horizons coalesce. The argument therefore leaves open which mode sets the gap of the full spectrum.

\section{Transmission of the slow resonance to the Cauchy horizon}\label{sec:transfer}
The decay rate in \eqref{slope} matters for regularity at the right future Cauchy horizon only if the slow mode reaches the blueshifted branch there. A zero of the transmission coefficient can remove this contribution, as happens for prograde scalar modes of the rotating BTZ black hole \cite{BTZ}. We determine the transmitted amplitude by following the slow pole to zero frequency.

Continue the radial solution $u$ across the event horizon in ingoing coordinates, with the electromagnetic component of $u_L$ set to unity. This normalization is analytic near $\epsilon=0$ since the pole is simple and $u_L(0)=u_+$. In the interior, $dr/dx=f<0$, so $x$ increases from $-\infty$ at $r_+$ to $+\infty$ at $r_-$. Write
\begin{equation}
 u\sim e^{-i\omega x}u_L(\epsilon)\quad(r\to r_+),\qquad
 u\sim e^{-i\omega x}A(\epsilon)+e^{i\omega x}A_{\rm out}(\epsilon)\quad(r\to r_-).
\end{equation}
Including the time dependence, the term proportional to $A$ varies as $e^{-i\omega(t+x)}$. It is this term that undergoes blueshift at the right Cauchy horizon.

At zero frequency the two horizon factors coincide. To separate their coefficients, first take $\omega\ne0$ and write $u=J_-A+J_+A_{\rm out}$, where $J_\pm\sim e^{\pm i\omega x}I$ at $r_-$. Symmetry of the potential makes the transpose Wronskian $W[J,u]=J^Tu'-J'{}^Tu$ independent of $x$. Evaluating it at $r_-$ gives
\[
 W[J_+,u]=-2i\omega A,\qquad W[J_-,u]=2i\omega A_{\rm out}.
\]
Here primes denote $x$ derivatives. At fixed interior $x$, the horizon solutions are holomorphic along the slow branch near $\epsilon=0$. Both Wronskians vanish at the origin since $u_0$ and $J_\pm$ are then bounded at $r_-$ and their derivatives tend to zero. As $i\omega=C_\ell\epsilon+O(\epsilon^2)$, both quotients have removable singularities along this branch. Taking the limit at fixed $x$ and then approaching $r_-$ gives $A_0+A_{{\rm out},0}=u_-$, where $u_-=u_0(r_-)$ and the subscript $0$ denotes the limit along the branch.

The difference of the amplitudes enters through $w=\partial_\epsilon u|_{\epsilon=0}$. Differentiating the horizon factors gives
\[
 w'(-\infty)=-C_\ell u_+,\qquad
 w'(+\infty)=C_\ell(A_{{\rm out},0}-A_0).
\]
Since $\omega^2=O(\epsilon^2)$, we have $H_0w=-V_1u_0$ and hence
\begin{equation}
\partial_x\bigl(u_0^Tw'-u_0'{}^Tw\bigr)=u_0^TV_1u_0 .
\end{equation}
The boundary term $u_0'{}^Tw$ vanishes at both ends because $w$ grows at most linearly and $u_0'$ decays exponentially. Integrating across the interior yields
\begin{align}
 C_\ell\bigl[u_-^T(A_{{\rm out},0}-A_0)+\|u_+\|^2\bigr]&=N_{\mathrm{int}},\\
 N_{\mathrm{int}}&=j\int_{r_+}^{r_-}\frac{dr}{r^2}=j(1/r_+-1/r_-)<0.
\end{align}
The sign follows from $f\,dx=dr$ and the decrease of $r$ towards the Cauchy horizon. Eliminating $A_{{\rm out},0}$ gives
\begin{equation}
u_-^TA_0=\frac12\left(\|u_-\|^2+\|u_+\|^2-\frac{N_{\mathrm{int}}}{C_\ell}\right)>0.\label{noncancel}
\end{equation}
Thus the interior integral adds to the two positive horizon contributions. For example, $(r_-,r_+,r_c)=(1,2,4)$ and $\ell=2$ give $N_{\rm int}=-3$ and $C_2=3/5$, so the projection is $9/2$ (figure~\ref{fig:limit}). For every fixed three-horizon geometry and fixed $\ell\ge2$, continuity now ensures $A(\epsilon)\ne0$ for all sufficiently small positive $\epsilon$. This single projection rules out simultaneous cancellation of the gravitational and electromagnetic amplitudes. It leaves open whether either component can vanish separately.

\section{Linear finite-energy obstruction}\label{sec:regularity}
We ask whether the metric perturbation can belong to $H^1_{\rm loc}$ in a regular gauge while the perturbed field strength belongs to $L^2_{\rm loc}$ across the right future Cauchy horizon \cite{Dias,HintzVasy}. The transmission identity \eqref{noncancel} gives only one projection of the two amplitudes. To see why this suffices, we identify the transverse derivative measured by each field.

\paragraph{Reconstruction at the Cauchy horizon.}
Set $u=t-x$, $v=t+x$ and $\rho=r-r_-$. In $(u,r)$ coordinates the radial metric is $-f\,du^2-2\,du\,dr$. Since $f=-2\kappa_-\rho+O(\rho^2)$, the ingoing factor takes the form
\[
 e^{-i\omega v}=e^{-i\omega u}(\rho/r_-)^p b_\omega(\rho),
 \qquad p=\frac{i\omega}{\kappa_-},\qquad \operatorname{Re}p=\beta_\omega ,
\]
where $b_\omega$ is smooth and nonzero at $\rho=0$. The outgoing solution is smooth there at fixed $u$.

For an axial vector harmonic $X_A$, write $h_{rA}=h_r X_A$ and $h_{AB}=2h_2D_{(A}X_{B)}$. An axial gauge generator $\xi_A=\xi X_A$ shifts $h_2$ by $-\xi$ and $h_r$ by $-\partial_r\xi+2\xi/r$. Thus
\[
 K_r=h_r-\partial_r h_2+2h_2/r
\]
is gauge invariant and equals $h_r$ in Regge--Wheeler gauge. The axial coefficient $\mathcal F_r$ of $\delta F_{rA}$ is also invariant since the background electric two-form has no angular legs.

In the electric conventions of \cite{DaghighGreen}, the radial amplitudes in $(t,r)$ coordinates obey $h_1=i\omega r\psi_g/f$, $h_0=-f(r\psi_g)'$ and $\bar f_{23}=j c_\gamma\psi_e$, with $c_\gamma=\sqrt a\,e^{-\gamma/2}/2$. Here the prime is taken at fixed $t$. Write $\Phi_s=e^{-i\omega t}\psi_s$ for $s=g,e$. Using $dt=du+dr/f$, together with $\bar f_{12}=\bar f_{23}'/j$ and $\bar f_{02}=-i\omega\bar f_{23}/j$, gives the exact identities at fixed $u$,
\begin{align}
 K_r&=e^{-i\omega t}(h_1+h_0/f)=-\partial_r(r\Phi_g),\\
 \mathcal F_r&=e^{-i\omega t}(\bar f_{12}+\bar f_{02}/f)=c_\gamma\partial_r\Phi_e .
\end{align}
For the ingoing branch of section~\ref{sec:transfer}, $\partial_r v|_u=2/f$ gives
\[
 \binom{K_r}{\mathcal F_r}_{\!\rm in}
 =\frac{2i\omega}{f}e^{-i\omega v}
 \left[\binom{r_- A_g}{-c_\gamma A_e}+O(\rho)\right].
\]
At finite coupling $c_\gamma>0$. For the nonzero slow frequency, at least one entry therefore has a nonvanishing term of order $\rho^{p-1}$. The volume density is regular, so its squared norm contains
\[
 \int_0^{\rho_0}\rho^{2\beta_\omega-2}\,d\rho .
\]
This diverges for $\beta_\omega\le1/2$, logarithmically at equality. An $H^1_{\rm loc}$ metric perturbation would give $K_r\in L^2_{\rm loc}$, and an $L^2_{\rm loc}$ field strength would give $\mathcal F_r\in L^2_{\rm loc}$. The transmitted mode violates at least one of these requirements in every regular gauge.

\paragraph{From a single mode to initial data.}
The simple pole in section~\ref{sec:slow} has a rank-one residue. Its excitation coefficient is a continuous linear functional of the exterior master data. A smooth velocity datum supported where the dual resonant state is nonzero gives a nonzero pairing. As shown in appendix~\ref{app:residue}, compactly supported interior corrections have transmission amplitudes holomorphic at the slow frequency. They cannot cancel this residue.

To test whether the rest of the solution could restore finite energy, project onto the chosen harmonic and take $Y=r\Phi_g$ if $A_g\ne0$, or $Y=\Phi_e$ otherwise, now using the full time-dependent fields. At fixed $u$, $dr/dv=f/2$ and $|f|$ is comparable to $e^{-\kappa_-v}$ on compact $u$ intervals near the horizon. The reconstruction identities therefore imply that a joint extension would require
\[
 \int_I du\int_{v_0}^\infty e^{\kappa_-v}|\partial_v Y(u,v)|^2\,dv<\infty
\]
on each such interval $I$. Choose $\zeta\in C^\infty_c(I)$ with unit integral and set $D(v)=\int_I\zeta(u)\partial_vY(u,v)\,du$. By Cauchy--Schwarz,
\[
 \left|\int_{v_0}^{\infty}e^{izv}D(v)\,dv\right|
 \le \|e^{\kappa_-v/2}D\|_{L^2(dv)}
 \left(\int_{v_0}^{\infty}e^{-(\kappa_-+2\operatorname{Im}z)v}\,dv\right)^{1/2}.
\]
The transform is thus holomorphic for $\operatorname{Im}z>-\kappa_-/2$. Yet the contour argument in appendix~\ref{app:residue} gives a pole at $z=\omega_{\rm slow}$ whenever the mode is excited. Its residue is proportional to $-i\omega_{\rm slow}$ times $r_-A_g$ or $A_e$. The leading outgoing term depends only on $u$ and drops out upon differentiation. The radial corrections carry an extra factor of $\rho$ and are regular in the transform at this pole. For $\beta_{\rm slow}<1/2$ we have a contradiction, irrespective of the damping rates of other multipoles.

\paragraph{Fixed-geometry theorem.}
Fix a charged background with three simple positive horizons, the time normalization of section~\ref{sec:model} and an axial multipole $\ell\ge2$. There exists $\epsilon_0>0$ such that for $0<\epsilon<\epsilon_0$ the simple, purely damped pole \eqref{slope} has $0<\beta_{\rm slow}<1/2$ and $A\ne0$. Consider smooth exterior radiative data with support in fixed compact sets permitting excitation, together with the independent smooth compactly supported interior corrections of appendix~\ref{app:residue}. Outside the proper closed linear subspace on which the excitation vanishes, these data admit no joint $H^1_{\rm loc}\times L^2_{\rm loc}$ extension across the right future Cauchy horizon.

The threshold may depend on the geometry and on $\ell$. The argument gives no uniform threshold as two horizons coalesce. It concerns linear perturbations of smooth data and leaves both continuous metric extendibility and nonlinear evolution open. For the distinct role of rough data see \cite{Rough}.

For real data the purely imaginary frequency allows a real normalization of the mode. Each of the $2\ell+1$ real harmonics can be excited independently. For any finite $L$, take $\epsilon$ below the smallest threshold for $2\le\ell\le L$. In a data space allowing all these harmonics, joint extendibility then requires
\[
 \sum_{\ell=2}^{L}(2\ell+1)=(L+1)^2-4
\]
independent real linear conditions. Satisfying them removes these particular residues and gives no guarantee of extendibility.

\subsection{Dyonic backgrounds}
A constant duality rotation carries the electric result to dyonic backgrounds \cite{ModMax,MMgravity,Bordo}. For the corresponding treatment of Maxwell perturbations see \cite{Pereniguez}. Define $G_{\mu\nu}=-2\partial\mathcal L/\partial F^{\mu\nu}$ and $\mathcal H={}^\star G$. The magnetic and electric charges $Q_m,Q_e$ are the fluxes of the closed forms $F,\mathcal H$, respectively, divided by $4\pi$. With consistent orientations,
\[
 \binom{F'}{\mathcal H'}=
 \begin{pmatrix}\cos\vartheta&\sin\vartheta\\-\sin\vartheta&\cos\vartheta\end{pmatrix}
 \binom{F}{\mathcal H},\qquad q^2=e^{-\gamma}(Q_e^2+Q_m^2).
\]
The rotation preserves the ModMax constitutive relation and stress tensor, leaving the metric unchanged. At fixed angle its linearization is
\[
 h'=h,\qquad
 \delta F'=\cos\vartheta\,\delta F+\sin\vartheta
 \left[{}^\star\delta G+(\delta{}^\star)G\right],
\]
where $\delta G$ includes the inverse metric variation. The radial electric and magnetic fields are parallel in an adapted orthonormal frame, so $S^2+P^2=(E^2+B^2)^2/4>0$. At finite coupling the map and its inverse are therefore algebraic with smooth coefficients near the horizon. Since $h\in H^1_{\rm loc}$ implies $h\in L^2_{\rm loc}$, both maps preserve the required joint regularity. Covariance ensures compatibility with gauge transformations, and the stationary rotation is regular at both exterior horizons, preserving the radiation conditions.

A joint extension of the rotated perturbation would consequently give one for the original electric perturbation by the inverse rotation. The obstruction holds at every charge angle for the duality image of the electric axial data. The rotated electromagnetic perturbation may mix the two parities.

\section{Spectral results at fixed geometry}\label{sec:spectra}
\subsection{Collocation and two-sided matching}
We first locate candidate frequencies by Chebyshev collocation of the coupled radial equations. To check a selected pole, we integrate the regular solutions from the event and cosmological horizons and match their values and derivatives at a common radius (appendix~\ref{app:numerics}). A separate calculation between $r_+$ and $r_-$ determines the transmitted amplitudes.

Figure~\ref{fig:limit} tests both calculations on $(r_-,r_+,r_c)=(1,2,4)$ for $\ell=2$. At $\gamma=3,4,5$, the damping rate exceeds $C_2 e^{-2\gamma}$ by $2.29\%$, $0.298\%$ and $0.0401\%$, respectively. The relative correction falls by roughly $e^{-2}$ per unit increase in $\gamma$, as expected from \eqref{slope}. Over the same range the projection $u_-^TA$ increases from $4.411450$ to $4.498396$, reaching $4.499783$ at $\gamma=6$. The damping rate thus approaches zero while the projected amplitude approaches the finite value $9/2$.

\begin{table}[ht]\centering
\begin{tabular}{rcc}\toprule
$N$&$\beta_\omega$ at $\gamma=0$, $\ell=2$&$\beta_\omega$ at $\gamma=4$, $\ell=2$\\\midrule
48&2.044532816&0.02827245600\\
68&2.044532815&0.02827245599\\
90&2.044532819&0.02827245599\\
120&2.044532841&0.02827245599\\
150&2.044533065&0.02827245600\\
\bottomrule\end{tabular}
\caption{Collocation results for the purely imaginary $\ell=2$ poles at $r_+/r_c=0.2$ and $q/q_{\rm ext}=0.98$. Each component uses $N+1$ points on the rational grid of appendix~\ref{app:numerics}. Extra digits show the variation with resolution.}\label{tab:convergence}
\end{table}

\subsection{Comparison with Reissner--Nordstr\"om--de Sitter at fixed geometry}
We use the black hole in table~1 of \cite{Dias}, with $r_c=1$, $r_+=0.2$ and $q/q_{\rm ext}=0.98$. Here $q_{\rm ext}$ is evaluated at $r_-=r_+$ with $r_+$ and $r_c$ held fixed. This gives $r_-=0.1915356703$ and $\kappa_-=0.0980047618$. In the Maxwell limit we recover the near-extremal quadrupole frequency $\omega r_c\simeq-0.200374i$ of \cite{Dias}. Its damping ratio, $\beta_\omega\simeq2.04453$, is the smallest in our Maxwell sample.

Table~\ref{tab:convergence} shows the sensitivity to radial resolution. The Maxwell values drift in the last digits at large $N$, with a spread of about $2.5\times10^{-7}$. At $\gamma=4$ the spread is below $1.1\times10^{-11}$. For this pole, double-precision shooting gives $\beta_\omega=0.028272455875$, whereas Taylor matching with 42-digit arithmetic gives $0.0282724559953$ at both orders 40 and 54. The difference between the two matching calculations exceeds the spread in collocation values. We therefore quote fewer digits in table~\ref{tab:benchmark}.

\begin{table}[tb]\centering
\small\setlength{\tabcolsep}{3.5pt}\begin{tabular}{rrrrrrr}\toprule
$\gamma$&$-\mathrm{Im}\omega$&$\beta_\omega$&$\beta_{\rm lead}$&rel. diff. & $A_g$&$A_e$\\\midrule
0 (Maxwell)&0.200374&2.04453&--&--&--&--\\
2.61293793&0.049002381&0.5&0.45083518&10.91\%&1.003006&1.014767\\
3&0.021196293&0.21627819&0.20788347&4.038\%&1.003377&1.018721\\
4&0.0027708353&0.028272456&0.028133968&0.4922\%&1.002581&1.020474\\
5&0.0003734005&0.003810024&0.0038075186&0.0658\%&1.002449&1.020683\\
\bottomrule\end{tabular}
\caption{Maxwell reference and slow axial quadrupole at fixed $(M,q,\Lambda)$. Frequencies are in units of $r_c^{-1}$. The relative difference is $(\beta_\omega-\beta_{\rm lead})/\beta_{\rm lead}$, where $\beta_{\rm lead}=C_2e^{-2\gamma}/\kappa_-$ and $C_2r_c=8.219285$. We set $u_{L,e}=1$ and $x=0$ at the interior matching midpoint. The Maxwell row refers to the reference mode.}\label{tab:benchmark}\end{table}
As $\gamma$ increases, the polar spectrum retains its Maxwell values. The axial quadrupole, by contrast, reaches $\beta_{\rm slow}=1/2$ at $\gamma_\times\simeq2.61293793$. We found this crossing by fixing $\omega=-i\kappa_-/2$ and solving the exterior matching equation for $\gamma$. Both transmitted components are nonzero there. At $\gamma=4$ the damping ratio has fallen to $0.02827$ while $\kappa_-$ is unchanged. The change in regularity on this background can thus be traced to slower exterior decay. The crossing locates the threshold for this particular pole. Another transmitted mode could already obstruct finite energy at a smaller coupling.

\begin{figure}[ht]
\centering\includegraphics[width=.84\linewidth]{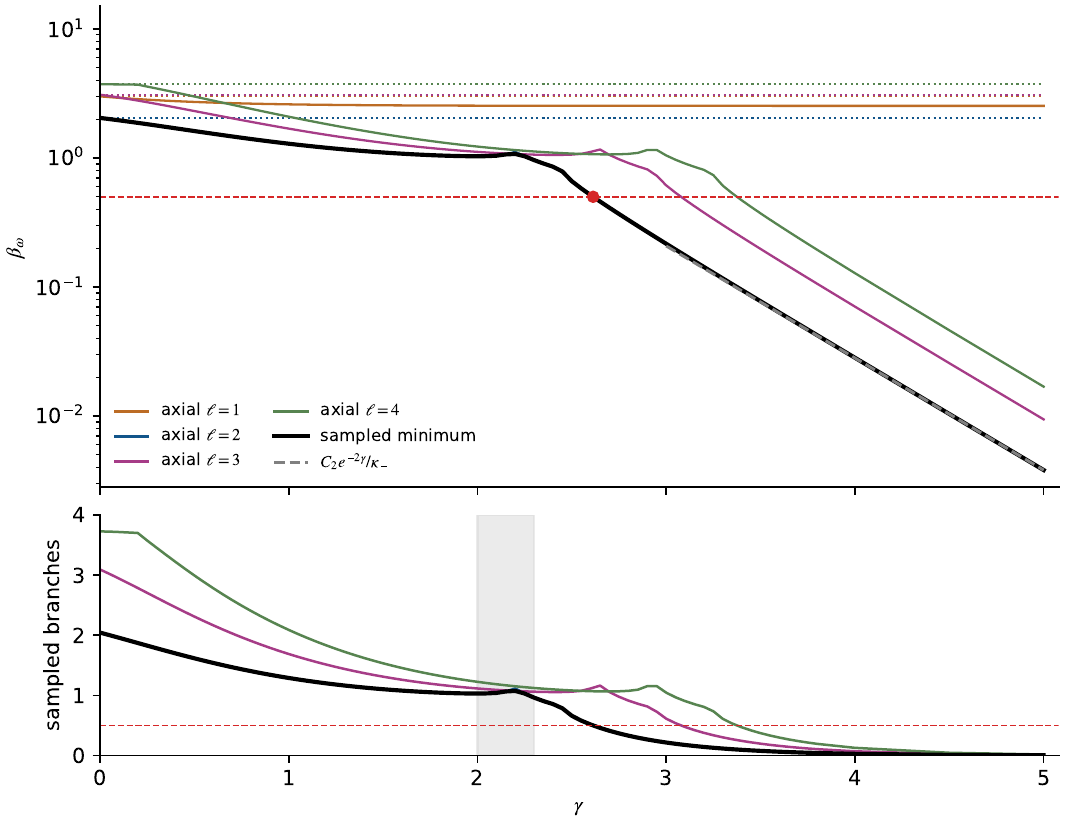}
\caption{Damping ratios at $r_+/r_c=0.2$ and $q/q_{\rm ext}=0.98$. Solid and dotted coloured curves show the sampled axial and polar minima for each $\ell$. The black curve follows the smallest retained ratio. The grey dashed line gives the leading quadrupole prediction \eqref{slope}, and the red point marks the independently matched crossing. The shaded interval in the lower panel highlights the competition between multipoles.}
\label{fig:benchmark}
\end{figure}

The minimum in figure~\ref{fig:benchmark} need not follow one pole. At $\gamma=2.15,2.20,2.25$ the minimizing axial multipoles are $\ell=2,3,2$, respectively. By $\gamma=2.30$ the selected quadrupole has $\operatorname{Re}(\omega r_c)\simeq0.01543$. A change of the minimizing mode can therefore produce a kink in the envelope even when the individual frequencies vary smoothly.
\subsection{A finite survey of the spectrum}\label{sec:scan}
We sampled 48 geometries at nine couplings, using $r_+=1$ and
\[\begin{aligned}
 y=r_+/r_c&\in\{0.1,0.2,0.4,0.6,0.8,0.95\},\\
 z=r_-/r_+&\in\{0.1,0.3,0.5,0.7,0.85,0.95,0.98,0.995\},\\
 \gamma&\in\{0,0.5,1,1.5,2,2.5,3,4,5\}.
\end{aligned}\]
At each point we searched both parities for $1\le\ell\le4$ and retained roots passing the resolution test in appendix~\ref{app:numerics}. Some multipoles yielded no accepted root. At $(y,z)=(0.1,0.995)$ in the Maxwell limit none passed. A retained minimum gives an estimate of the damping of an individual mode and can miss a more slowly decaying one.

\begin{figure}[ht]
\centering\includegraphics[width=\linewidth]{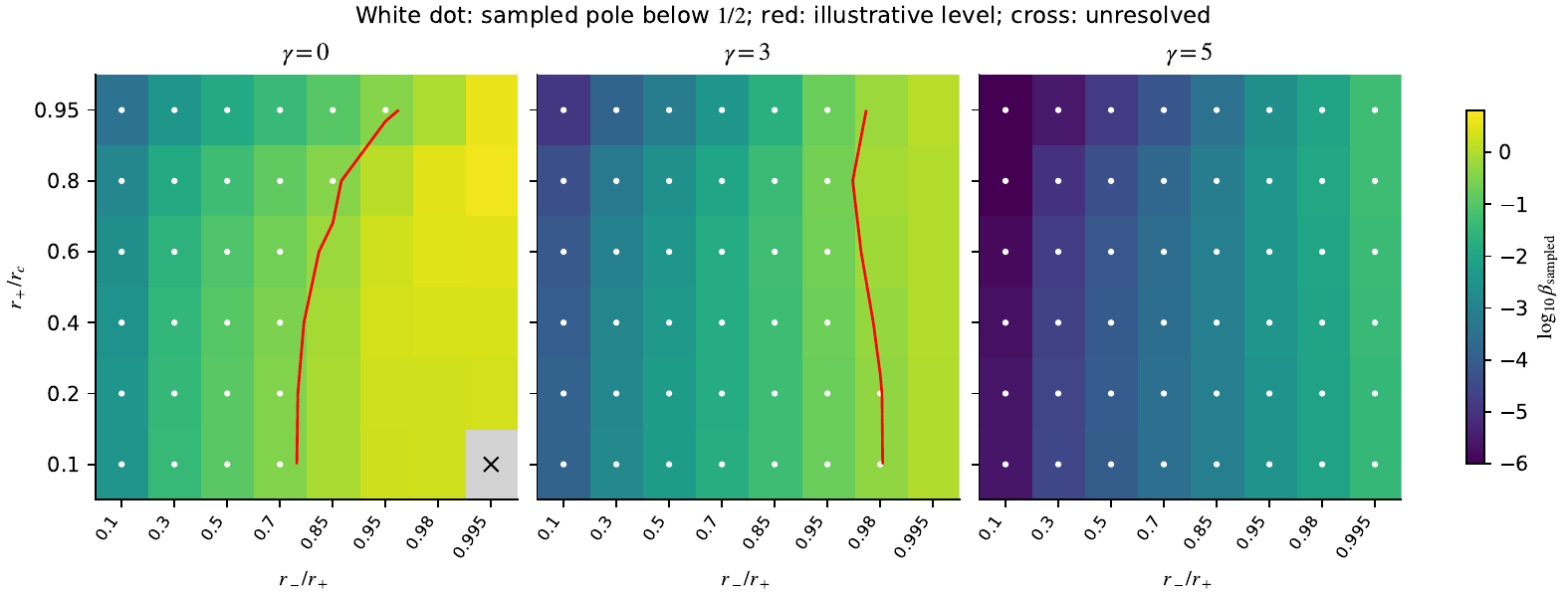}
\caption{Smallest retained $\beta_\omega$ at three of the nine couplings. A white dot marks a sampled exterior pole below $1/2$. The cross marks the unresolved Maxwell case. The red curve interpolates the level $1/2$ between grid points. The axes space the sampled ratios equally. The absence of a dot does not establish extendibility.}
\label{fig:scan}
\end{figure}

In figure~\ref{fig:scan}, 27 of the 47 resolved Maxwell geometries have a sampled pole below $1/2$. The count rises to 38 of 48 at $\gamma=3$ and to all 48 at $\gamma=5$. These counts concern exterior decay alone. To check whether the slowly decaying radiation reaches the Cauchy horizon, we independently matched the axial quadrupole and computed its transmission at $\gamma=5$ on each geometry.

Two double-precision integrations agreed to within $|\Delta\lambda|<\max(2\times10^{-8},10^{-3}\lambda)$ and $\|\Delta A\|<10^{-2}$, with $u_-^TA>0.05$, in 44 cases. We recomputed the other four using 48-digit arithmetic, finding the root at Taylor order 48 and checking its residual and transmission at order 60. The largest resulting $\beta_{\rm slow}$ was $0.0487442$ at $(y,z)=(0.95,0.995)$, and the smallest $u_-^TA$ was $1.61282$ at $(0.8,0.995)$. Thus a single transmitted quadrupole suffices on each sampled background. Section~\ref{sec:regularity} allows the required coupling to depend on the geometry.

The crossing calculation in figure~\ref{fig:cold} is more sensitive to precision. We retained double-precision estimates only when $|\Delta\gamma_\times|<0.002$ and $\|\Delta A\|<0.005$, using higher-precision results wherever available. At $(y,z)=(0.8,0.998)$, for example, the two estimates differed by $0.657$. Taylor matching gave $\gamma_\times\simeq4.30738$.

\section{Asymptotic spectral families and limits}\label{sec:families}
At fixed geometry the slow pole approaches the origin as $\gamma$ increases. Near a cold black hole the blueshift rate $\kappa_-$ also approaches zero. Which scale wins depends on how the two limits are taken. We examine this competition and compare the coupled spectrum with the photon-sphere, near-horizon and cosmological families familiar from Reissner--Nordstr\"om--de Sitter black holes \cite{Cardoso,Dias}.

\subsection{Photon-sphere regime}
At fixed $0<\epsilon<1$, the two diagonal entries of the axial potential differ by $(1-\epsilon)jW+O(W)$, where $W=f/r^2$. The mixing term is $O(\sqrt j\,W)$ and shifts each eigenvalue by only $O(W)$. Both leading barriers therefore peak at the same radius. For the outer maximum we find
\begin{equation}
r_{\mathrm{ph}}=\frac{3M+\sqrt{9M^2-8q^2}}2,\qquad
\Omega_{\mathrm{ph}}=\sqrt{W(r_{\mathrm{ph}})},\qquad
\lambda_{\mathrm{ph}}=\sqrt{-\frac{W_{,xx}(r_{\mathrm{ph}})}{2W(r_{\mathrm{ph}})}}.
\end{equation}
Leading-order barrier matching gives, at fixed overtone $n$,
\begin{equation}
\omega_\pm=\sqrt j\,c_\pm\Omega_{\mathrm{ph}}-i(n+1/2)\lambda_{\mathrm{ph}}+o(1),\quad c_+=1,\quad c_-=e^{-\gamma}.
\end{equation}
The two characteristic speeds split the real frequencies. The damping rates agree at leading order because the constant multiplying each barrier cancels in the ratio of curvature to height. This expansion loses its scale separation near $\epsilon=1$ and requires a large light-sector barrier $\epsilon j\gg1$ near $\epsilon=0$.

For $(r_-,r_+,r_c)=(1,2,4)$, $\gamma=1$, $\ell=40$ and $n=0$, the predicted real parts are $3.643557$ and $1.340390$ in the order $(+,-)$. Collocation gives $3.642335$ and $1.339492$. Both numerical damping rates round to $0.033179$, compared with $0.033182$ from the barrier curvature.

\subsection{Cold near-extremality at fixed coupling}\label{sec:cold}
Let $\delta_c=1-r_-/r_+$ with $y=r_+/r_c$ fixed in $(0,1)$, and let $r_0$ denote the limiting double horizon. At the cold endpoint,
\begin{equation}
\Lambda r_0^2=\frac{3y^2}{1+2y+3y^2},\quad
\frac{q_0^2}{r_0^2}=1-\Lambda r_0^2,\quad
d_c=1-2\Lambda r_0^2=\frac{(1-y)(1+3y)}{1+2y+3y^2}>0 .
\end{equation}
The horizon block is AdS$_2\times S^2$ to leading order, with AdS$_2$ radius $r_0/\sqrt{d_c}$ and $\kappa_\pm r_+=d_c\delta_c/2+O(\delta_c^2)$. Diagonalizing the extremal horizon matrix gives effective masses $m_\pm^2=b_\pm/r_0^2$ and weights
\begin{equation}
h_\pm=\frac12+\sqrt{\frac14+\frac{b_\pm}{d_c}},\qquad
B(r_0)=\begin{pmatrix}a&-2q_0\sqrt a/r_0\\-2q_0\sqrt a/r_0&\epsilon j+4q_0^2/r_0^2\end{pmatrix}.
\end{equation}
Here $b_-\le b_+$ are the eigenvalues of $B(r_0)$. For $\ell\ge2$ its trace is positive and its determinant is $\epsilon ja$, so both weights exceed unity at finite coupling. With $s=i\omega/\kappa_+$ and $R=(r-r_+)/(r_+-r_-)$, the ingoing solution for either weight $h$ is proportional to
\[
 [(1+R)/R]^{s/2}{}_2F_1(1-h,h;1-s;-R).
\]
At large $R$ the coefficient of $R^{h-1}$ is
\[
 \frac{\Gamma(1-s)\Gamma(2h-1)}{\Gamma(h)\Gamma(h-s)} .
\]
If matching to the exterior suppresses this growing term, a noninteger $h$ gives $s=h+n$ for $n=0,1,\ldots$. For integer $h$, the poles of $\Gamma(1-s)$ and $\Gamma(h-s)$ coincide at these values. The same quantization argument then fails. Even for noninteger $h$, the throat calculation alone cannot impose the cosmological boundary condition.

For $r_+=2$, $r_c=4$, $\ell=2$ and $\gamma=1$, the light weight is $h_-=1.6100809$. As $r_-$ increases through $1.95,1.98,1.99$, two-sided matching gives $-\operatorname{Im}\omega/\kappa_+=1.660622,1.629707,1.619800$. To compare with the regularity criterion we instead divide by $\kappa_-$ in table~\ref{tab:coldfixed}. Their ratio tends to unity as $\delta_c\to0$.

\begin{table}[ht]\centering
\begin{tabular}{ccc}\toprule
$\delta_c$&$\beta_\omega$ ($\gamma=3$)&$\beta_\omega$ ($\gamma=5$)\\\midrule
$10^{-3}$&1.00783369&0.17483489\\
$10^{-4}$&1.00897002&1.00011640\\
$10^{-5}$&1.00908892&1.00015520\\
$10^{-6}$&1.00910077&1.00016700\\
$h_-$ (cold)&1.00910207&1.00016835\\
\bottomrule\end{tabular}
\caption{Selected axial quadrupole roots at $y=0.2$. For each geometry we seeded Taylor matching with the smallest positive damping ratio among the imaginary-axis candidates at $N=100$. The last row gives the analytic weight, since $\beta_\omega$ is undefined at extremality.}\label{tab:coldfixed}
\end{table}

At $\gamma=5$ and $\delta_c=10^{-6}$ the collocation estimates at $N=80,100,120$ are $1.00514$, $0.99867$ and $0.99920$. They lie on both sides of the first singularity of the event-horizon Frobenius recursion, $\beta_\omega=\kappa_+/\kappa_-=0.999997875$. We repeated the matching with 65-digit arithmetic at Taylor order 68 and evaluated the column-normalized determinant at order 80. For $\gamma=3$ and $5$ the refined ratios are $1.009100768168$ and $1.000167002942$, with absolute residuals below $2\times10^{-57}$ and $3\times10^{-60}$, respectively. These residuals test the selected roots. They do not count zeros on either side of the singularity.

At $\gamma=5$ the selected ratio rises from $0.174835$ to $1.000116$ as $\delta_c$ decreases from $10^{-3}$ to $10^{-4}$. Over the same step, extrapolating \eqref{slope} gives $0.174642$ and $1.749421$. The second estimate lies outside the range of the matching argument below. The roots in the table are selected independently at each separation, so the change need not follow a single pole. In particular, a selected ratio above $1/2$ cannot exclude a more slowly decaying mode elsewhere in the spectrum.

\subsection{Matched double scaling and the cold crossing}
To keep the damping and blueshift rates comparable, take $\epsilon=O(\delta_c)$ and $\lambda=i\omega=O(\kappa_+)$ at fixed $y$ and $\ell\ge2$. We seek a purely damped mode with $\lambda/\kappa_+$ in a compact subinterval of $(0,1)$, below the first Frobenius singularity. For fixed $R=(r-r_+)/(r_+\delta_c)$ the lapse is $f=d_c\delta_c^2R(R+1)+o(\delta_c^2)$. Up to a choice of origin,
\begin{equation}
\kappa_+ x\simeq\frac12\log\frac{R}{R+1}.
\end{equation}
At $\epsilon=0$ the horizon matrix annihilates $u_0(r_0)$. The light equation is therefore free at leading order, with ingoing solution $u_0(r_0)e^{-\lambda x}$. In the overlap $1\ll R\ll\delta_c^{-1}$ this solution tends to $u_0(r_0)$ and carries a projected derivative $-\lambda\|u_0(r_0)\|^2$. The orthogonal channel remains massive. Its growing solution must be fixed by matching to the exterior.

For the outer expansion we assume a bounded leading profile with this light amplitude. At the cold endpoint the boundary term in \eqref{eq:energy} vanishes for bounded static solutions since $f$ has a double zero and the regular static branches have vanishing $x$ derivative. The two squares at $\epsilon=0$ then select $u_0(r)$ uniquely with the chosen normalization.

For an exact mode define $\mathcal W=u_0^T\partial_x\Psi-(\partial_xu_0)^T\Psi$. The equations give
\begin{equation}
\partial_x\mathcal W=\epsilon u_0^TV_1\Psi+\lambda^2 u_0^T\Psi.
\end{equation}
Cut off the outer integral at $r-r_+=r_+\delta_c^\nu$ with $0<\nu<1$. Since $dx=dr/f$, the throat end contributes $O(\delta_c^{2-\nu}/r_+)$ to the $\lambda^2$ integral for a bounded profile. At the cosmological end we can match at $x=O(r_+|\log\delta_c|)$, with the potential already negligible and $|\lambda x|\ll1$. The outgoing wave then supplies $+\lambda\|u_c\|^2$. In the term proportional to $\epsilon$, replacing $\Psi$ by $u_0$ reduces the integral to $j\int_{r_0}^{r_c}dr/r^2$. The two endpoint contributions give
\begin{equation}
\lambda\left(\|u_0(r_0)\|^2+\|u_c\|^2\right)\simeq
\epsilon j(1/r_0-1/r_c).
\label{eq:doublescale}
\end{equation}
In particular the predicted limiting ratio is $\beta_\omega\simeq C_\ell\epsilon/\kappa_-$ in this double scaling (with $\kappa_+/\kappa_-\to1$). The limiting coefficient is finite and positive,
\begin{equation}
r_0 C_{\ell,0}=\frac{j(1-y)}{2+\frac{4q_0^2}{a r_0^2}(1+y^2)}.
\end{equation}
This leading matched balance predicts the cold crossing
\begin{equation}
\gamma_\times^{\rm est}=\frac12\log\frac{2C_\ell}{\kappa_-}
=-\frac12\log\delta_c+\frac12\log\frac{4r_0 C_{\ell,0}}{d_c}+o(1).
\label{eq:coldcross}
\end{equation}
The $o(1)$ refers to the expansion of the explicit estimate. We have no uniform error bound for the full matching determinant near $\lambda/\kappa_+=1,2,\ldots$. In the interior the leading light solution on fixed rescaled intervals is again a free ingoing wave. With the midpoint normalization this suggests $A\simeq u_0(r_0)$ and $A_{\rm out}\simeq0$.

\begin{figure}[ht]
\centering\includegraphics[width=\linewidth]{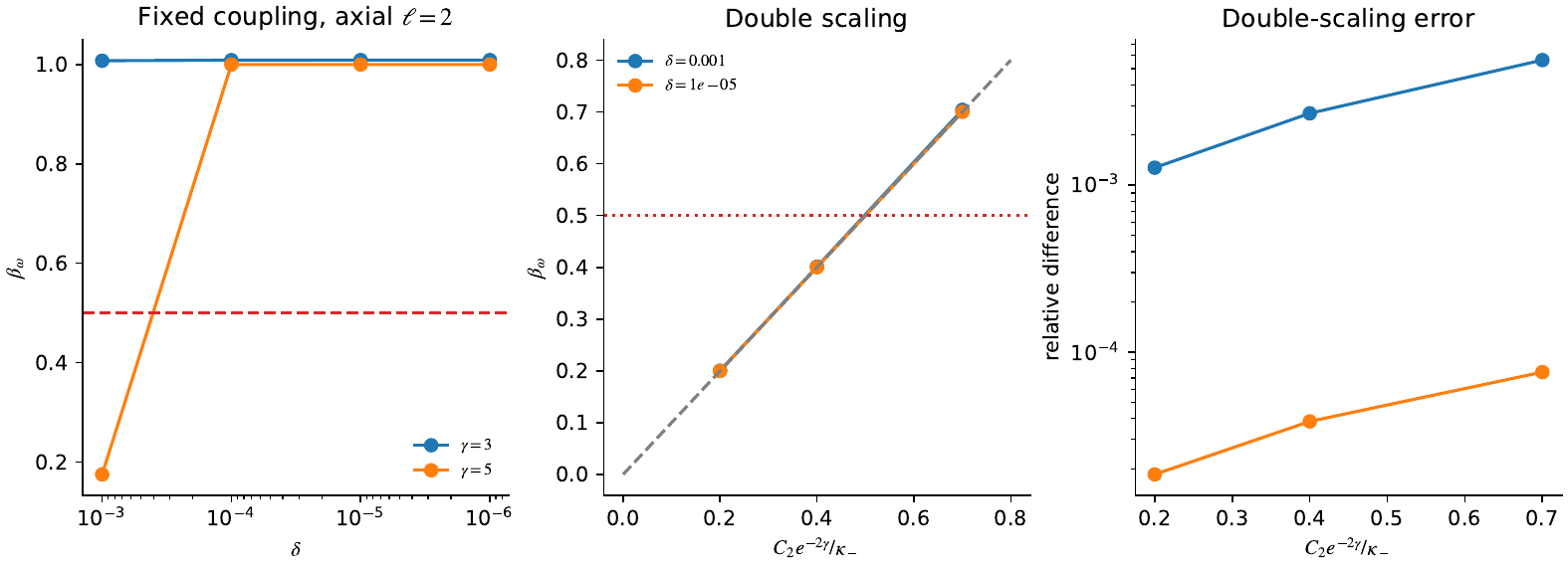}
\caption{Axial quadrupole at $y=0.2$. The left panel connects independently selected roots at fixed $\gamma$ (table~\ref{tab:coldfixed}). The middle panel compares the matched frequencies with the leading prediction (diagonal) when coupling and geometry vary together. The right panel shows the absolute relative difference. Here $\delta=\delta_c$.}\label{fig:scaling}
\end{figure}

For $y=0.2$ and $\ell=2$, we held $C_2\epsilon/\kappa_-$ at $0.2,0.4,0.7$ and solved the coupled equations. The corresponding ratios were $0.20025479,0.40107894,0.70393599$ at $\delta_c=10^{-3}$ and $0.20000370,0.40001536,0.70005307$ at $10^{-5}$ (figure~\ref{fig:scaling}).

\begin{figure}[ht]
\centering\includegraphics[width=.86\linewidth]{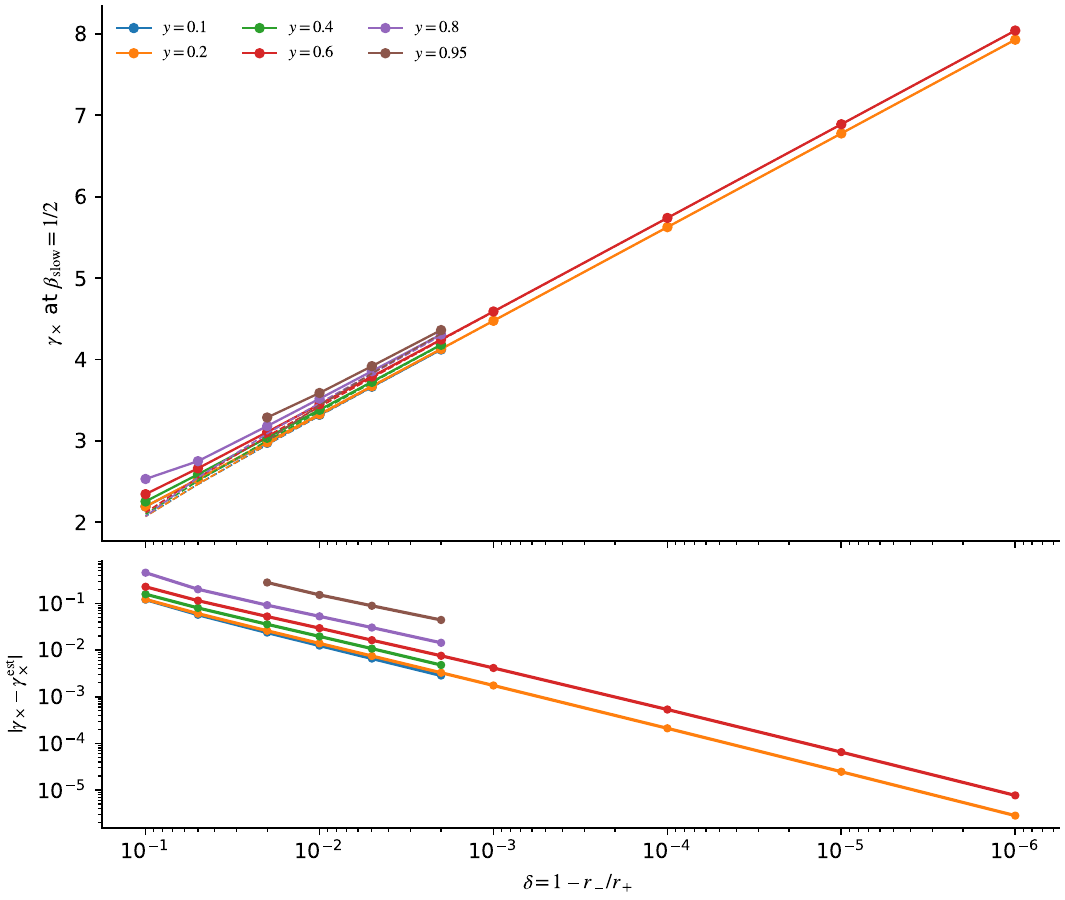}
\caption{Cold slow-pole crossings (markers) and estimate \eqref{eq:coldcross} (dashed lines); the lower panel resolves their differences. For near-Nariai ratios, some less cold points are omitted when the target lies outside the matching strip or the sign bracket fails. The $y=0.1,0.2$ curves nearly overlap because their dimensionless coefficients $2C_2/\kappa_-$ are close. Crossing tests extend to $\delta_c=10^{-6}$ for $y=0.2,0.6$.}\label{fig:cold}
\end{figure}

A direct test of the logarithmic term in \eqref{eq:coldcross} is to reduce $\delta_c$ by a factor of ten. The leading prediction for the increase in $\gamma_\times$ is $\tfrac12\log 10\simeq1.15129$, independent of $y$. From $10^{-5}$ to $10^{-6}$ we find increases of $1.15128$ at $y=0.2$ and $1.15125$ at $y=0.6$ (figure~\ref{fig:cold}). The final crossings are $7.92889853$ and $8.04144663$, respectively. At both points $|A_e-1|<2\times10^{-6}$ and the electromagnetic component of $A_{\rm out}$ has magnitude below $3\times10^{-6}$. These tests concern the transmitted quadrupole. They do not locate a boundary for the full spectrum.

\subsection{Nariai limit and overdamped modes}
In the separate limit $r_+\to r_c=r_N$ at fixed $r_-<r_N$, let $d_N=2\Lambda r_N^2-1>0$ and $\Delta=r_c-r_+$. At leading order
\begin{equation}
f\simeq\frac{d_N}{r_N^2}(r-r_+)(r_c-r),
\qquad
\kappa_+\simeq\frac{d_N\Delta}{2r_N^2},
\qquad
\frac{f}{r^2}\simeq\frac{\kappa_+^2}{d_N}\operatorname{sech}^2(\kappa_+x).
\end{equation}
Let $b_-\le b_+$ now denote the eigenvalues of $B(r_N)$ at the Nariai endpoint. To leading order the eigenvectors are constant, and each channel reduces to a P\"oschl--Teller barrier. Its frequencies are
\begin{equation}
\frac{\omega}{\kappa_+}\simeq
\pm\sqrt{b_s/d_N-1/4}-i(n+1/2),\qquad s\in\{-,+\}.
\label{eq:nariai}
\end{equation}
The two signs give a frequency pair for each channel $s$. For $\ell\ge2$ the heavy eigenvalue satisfies $b_+\ge a\ge4$, whereas $\tau_N=d_N/4<1/4$. Only the light pair can become purely damped. Writing $K_N=4q^2/r_N^2$, the condition $\det[B(r_N)-\tau_N I]=0$ gives
\begin{equation}
\epsilon_* =\frac{\tau_N(a+K_N-\tau_N)}{j(a-\tau_N)},
\end{equation}
where $0<\epsilon_*<1$ follows from $0<K_N=2(1-d_N)<2$ and $a=j-2\ge4$. Since $\det[B(r_N)-\tau_N I]=j(a-\tau_N)(\epsilon-\epsilon_*)$, the light pair is purely imaginary for $\epsilon<\epsilon_*$. This threshold applies to the leading Nariai problem.

For $b_-\ll d_N$ the least damped root has $-\operatorname{Im}\omega/\kappa_+\simeq b_-/d_N$. Using $b_-=\epsilon ja/(a+K_N)+O(\epsilon^2)$ recovers the small-separation limit of $C_\ell\epsilon/\kappa_+$ in \eqref{slope}. At $r_-=1$, $r_N=2$, $\gamma=2$ and $\ell=2$, however, $b_-/d_N=0.205223$ is close to $1/4$. Keeping the square root in \eqref{eq:nariai} gives $0.288394$, in good agreement with the numerical ratio $0.287884$ at $r_+=2$, $r_c=2.005$.

The same change in damping also occurs away from the Nariai limit. For $(r_-,r_+,r_c)=(1,2,4)$ and $\ell=2$, solving for a simultaneous zero of the matching determinant and its frequency derivative gives $\gamma\simeq1.789910$, $\omega\simeq-0.0334046i$. The numerical pair coalesces on the imaginary axis and splits into two purely damped poles. The slower one approaches the strong-coupling law \eqref{slope}.

\subsection{Small black holes}
Take $r_+/r_c\to0$ at fixed $r_-/r_+$ and fixed finite $\gamma$. At fixed $0<r/r_c<1$, the mixing vanishes and the electromagnetic potential tends to $\epsilon j f/r^2$ with $f=1-r^2/r_c^2$. The regular radial power at the origin satisfies $h(h-1)=\epsilon j$, $h>1$. In terms of $z_r=r^2/r_c^2$ and $\Omega=\omega r_c$, the solution regular at the origin is
\begin{equation}
\Psi=z_r^{h/2}(1-z_r)^{-i\Omega/2}
{}_2F_1\left(\frac{h-i\Omega}{2},\frac{h+1-i\Omega}{2};
h+\frac12;z_r\right).
\end{equation}
Continuation across $z_r=1$ gives the incoming coefficient proportional to
\begin{equation}\frac{\Gamma(h+1/2)\Gamma(-i\Omega)}{\Gamma((h-i\Omega)/2)\Gamma((h+1-i\Omega)/2)}.\end{equation}
By the duplication formula this coefficient is proportional, up to a nonvanishing factor, to $\Gamma(-i\Omega)/\Gamma(h-i\Omega)$. For noninteger $h$ its zeros give $i\Omega=h+n$, $n=0,1,\ldots$. For integer $h$ the gamma ratio reduces to the reciprocal of a polynomial, so these candidate zeros cancel. The limiting argument then supplies no such quantization condition.

For $\gamma=1$ and $\ell=2$ the lowest prediction is $h=1.530540$. Matching at $r_+/r_c=0.01$ and $r_-/r_+=0.5$ gives $-r_c\operatorname{Im}\omega=1.519159$. The limiting potential was obtained away from the shrinking horizon, so this comparison tests only a candidate family. Throughout the limit we approach zero charge through electric backgrounds with $S_0>0$. At exactly zero field the ModMax constitutive expansion used in section~\ref{sec:model} is unavailable for $\gamma>0$.

\clearpage
\section{Tidal response at an exactly extremal event horizon}\label{sec:aretakis}
At $r_-=r_+=r_0<r_c$ the surface gravity vanishes and the ratio $\beta_\omega$ is undefined. We now ask what a radial observer measures on crossing the degenerate event horizon. In particular, can an electromagnetic pulse initially confined to the exterior generate a gravitational tidal field that grows with the crossing time?

Coupled gravitational and electromagnetic perturbations exhibit horizon instability in extreme Reissner--Nordstr\"om \cite{LMRT}. The relation between horizon charges and near-horizon scaling has been studied for scalar fields and more general extremal perturbations \cite{KK,GZ}. Tidal amplification also occurs for corotating perturbations of extremal Kerr--Newman black holes \cite{GS}. In the spherical problem considered here, varying $\gamma$ changes the light conformal weight at fixed geometry.

\subsection{Horizon transport and a conserved quantity}
We measure lengths and times in units of $r_0$ and curvature in units of $r_0^{-2}$. Set $X=r-1$, $d=d_c$ and $q^2=(1+d)/2$. In advanced time $v$ the axial equation reads
\[
 2\partial_v\partial_X\Psi+\partial_X(f\partial_X\Psi)-U\Psi=0,\qquad U=B/r^2 .
\]
Let $U_k=\partial_X^k U|_{X=0}$ and $J_k=\partial_X^k\Psi|_{X=0}$, with all radial derivatives taken at fixed $v$. Using $f(1)=f'(1)=0$ and $f''(1)=2d$, we obtain
\begin{align}
 2\dot J_1&=U_0J_0,\nonumber\\
 2\dot J_2&=(U_0-2dI)J_1+U_1J_0,\label{eq:transport}\\
 2\dot J_3&=(U_0-6dI)J_2+(2U_1-f'''(1)I)J_1+U_2J_0.\nonumber
\end{align}
Let $u=(u_g,u_e)^T$ be a real unit eigenvector of $U_0$ with light eigenvalue $b=dh(h-1)$, where $h=h_-$. The coefficient of $J_1$ in the second equation vanishes upon projection onto $u$ when $h=2$. In fact,
\[
 \det(U_0-2dI)=j[(a-2d)\epsilon-2d].
\]
Since the larger eigenvalue is at least $a>2d$ for $\ell\ge2$, the crossing belongs to the light mode. It occurs at
\begin{equation}
 \epsilon_A=\frac{2d}{a-2d},\qquad
 \gamma_A=\frac12\log\frac{a-2d}{2d}.
\end{equation}
For $0<d<1$ and $\ell\ge2$ this lies at finite positive coupling. The derivative $db/d\epsilon=j u_e^2$ is positive, so $1<h<2$ for $\gamma>\gamma_A$. For $\ell=2$ the threshold tends to zero as $\Lambda r_0^2\to0$.

At $\gamma_A$, $U_0$ is invertible and \eqref{eq:transport} gives the exact conservation law
\begin{equation}
 \mathcal H_2=u^T(J_2-U_1U_0^{-1}J_1),\qquad \dot{\mathcal H}_2=0.
\end{equation}
The $J_1$ term cancels the contribution of $U_1J_0$ to $\dot{\mathcal H}_2$. If $\mathcal H_2\ne0$, the first two transverse derivatives cannot both decay. If $J_0,J_1\to0$, then $u^TJ_2\to\mathcal H_2$ and the third transport equation gives $u^TJ_3=-2d\mathcal H_2v+o(v)$. A pulse initially supported away from the horizon has $\mathcal H_2=0$. Its late-time response requires information from the exterior.

\subsection{A curvature component in free fall}
Write $S_g=r\psi_g$ in the normalization of section~\ref{sec:regularity}. The axial metric amplitudes in ingoing coordinates are $h_r=\partial_r S_g$ and $h_v=-\partial_v S_g-f\partial_r S_g$ (appendix~\ref{app:master}). A radial timelike geodesic of Killing energy per unit mass $E>0$ crosses the horizon with $(w^v,w^r)=(1/(2E),-E)$. We compare observers with the same $E$ at different crossing times.

Consider the angular trace-free part of $R_{\hat 0\hat A\hat 0\hat B}$ in the observer's orthonormal frame, with $R^\rho{}_{\sigma\mu\nu}=\partial_\mu\Gamma^\rho_{\nu\sigma}-\partial_\nu\Gamma^\rho_{\mu\sigma}+\cdots$. In Regge--Wheeler gauge the trace-free part of $\delta R_{a(A|b|B)}$ is $\nabla_{(a}h_{b)}D_{(A}X_{B)}$, where $\nabla$ acts on the orbit space. The terms from differentiating the sphere radius in $\delta\Gamma^a_{AB}=h^aD_{(A}X_{B)}$ cancel those from $\delta\Gamma^a_{bB}$ after symmetrization. For a radial observer the background angular tidal tensor is isotropic, so first-order changes of velocity and orthonormal frame contribute no angular shear in this gauge.

At the double horizon the orbit connection vanishes in $(v,r)$ coordinates. The mixed term drops out because $\partial_v h_r+\partial_r h_v=-\partial_r(f\partial_r S_g)=0$. Contracting with $w^aw^b$ gives the coefficient of the tensor harmonic on the unit sphere,
\begin{equation}
 \mathcal T_E=E^2(J_{2,g}+2J_{1,g})-\frac{\partial_v^2 J_{0,g}}{4E^2}.
 \label{eq:tidal}
\end{equation}
Since $q\ne0$ and $\ell\ge2$, the light eigenvector has $u_g\ne0$. Growth of $J_2$ along this direction therefore enters a measured curvature component if the other terms are subleading. This observable compares separate crossings. It gives no integrated strain for a single body and implies no divergence of a scalar curvature invariant.

\subsection{Matching the amplitude to exterior data}
For $1<h<2$ we estimate the response to an initial velocity $P$ with zero displacement. Choose a spacelike time coordinate $T=v-p(X)$ with $p(0)=0$ and $p'$ regular at the event horizon. Write $H=fp'-1$ and $W=(1-H^2)/f>0$ in the exterior. With the Laplace convention $\widetilde\Psi(s,X)=\int_0^\infty e^{-sT}\Psi(T,X)\,dT$, the leading outer problem at $s=0$ is
\begin{equation}
 -(f Z')'+UZ=WP,\qquad
 Z\sim A u X^{h-1}\quad(X\to0).
 \label{eq:outer}
\end{equation}
We impose boundedness at the cosmological horizon and exclude both singular powers at the event horizon. The boundary terms in \eqref{eq:energy} vanish for these conditions, so the static solution is unique. Here $A$ denotes the scalar coefficient of the regular light power.

For a nonzero, componentwise nonnegative velocity pulse compactly supported in the exterior, one can also fix the sign of $A$. Take $q>0$ and choose both components of $u$ positive. Write $Z=Z^+-Z^-$ for the componentwise positive and negative parts and let $\mathcal Q$ be the bilinear form of \eqref{eq:outer}. Since $U_{ge}<0$, testing with $Z^-$ gives
\[
 0\le \int (Z^-)^TWP\,dX
 =\mathcal Q(Z^-,Z^+)-\mathcal Q(Z^-,Z^-)
 \le -\mathcal Q(Z^-,Z^-).
\]
Positivity from \eqref{eq:energy} forces $Z^-=0$. On any compact interior interval the scalar strong minimum principle applied to each component, with the negative off-diagonal term moved to the source, gives strict positivity by coupling. If $A=0$, the only possible nonzero regular solution between the horizon and the pulse would start with the heavy eigenvector, whose components have opposite signs. Hence $A>0$. This argument applies in particular to the compact electromagnetic pulse below.

For $s$ with $\mathrm{Re}\,s>0$, the leading light equation is $d(X^2Y')'+2sY'-bY=0$. With $z=2s/(dX)$ the solution normalized to one at the horizon is
\[
 Y=e^{z/2}\sqrt{z/\pi}\,K_{h-1/2}(z/2)
 \sim\frac{\Gamma(2h-1)}{\Gamma(h)}z^{1-h}
 \quad (|s|\ll X\ll1).
\]
Matching the coefficient of $X^{h-1}$ gives $u^T\widetilde J_0\sim A\Gamma(h)(2s/d)^{h-1}/\Gamma(2h-1)$. For the velocity data below, $J_1(0)=J_2(0)=0$. Transforming the first two equations in \eqref{eq:transport} then gives
\[
 u^T\widetilde J_2=\frac{b(b-2d)}{4s^2}\,u^T\widetilde J_0
 +\frac{1}{2s}u^TU_1\widetilde J_0 .
\]
The first term scales as $s^{h-3}$. If mixing with the heavy channel is subleading, the inverse transform of this term gives the leading tidal response,
\begin{equation}
 \mathcal T_E\sim E^2u_g\,C v^{2-h},\qquad
 C=\frac{A\Gamma(h)(2/d)^{h-1}b(b-2d)}
 {4\Gamma(2h-1)\Gamma(3-h)} .
 \label{eq:matchedtidal}
\end{equation}
Reversing $u$ changes the signs of both $A$ and $u_g$ and leaves the prediction unchanged. For the positive compact pulse, $b-2d<0$ fixes the sign of the predicted coefficient in our harmonic convention. At $h=2$ this term vanishes for finite $A$. The charge-carrying solution at the threshold has different initial data.

The conservation law and the reconstruction \eqref{eq:tidal} are exact. Equation~\eqref{eq:matchedtidal} additionally assumes a regular outer limit, subleading mixing and dominance of the small-frequency branch in the inverse transform. We test the resulting amplitude independently below. A uniform resolvent estimate for general data remains open.

\subsection{Time evolution and independent amplitude test}
Take $\ell=2$, $r_c=2$, $d=5/11$, $M=9/11$, $q^2=8/11$, $E=1$. Here $f=X^2(1-X)F$, $F=(r+4)/(11r^2)$. Choosing $p'=2X^2/f$ gives $H=2X^2-1$ and $W=4(1+X)/F$. The full equations on $0\le X\le1$ are
\[
 W\Psi_{TT}=(f\Psi_X)_X-2H\Psi_{TX}-H'\Psi_T-U\Psi .
\]
We discretize in $X$ on $N+1$ Chebyshev--Lobatto points, using the limiting evolution equations at both horizons. We advance the resulting system with the matrix exponential over steps of $\Delta T=4$. At $X=0$, $T=v$, but radial differentiation at fixed $v$ requires $\partial_X-p'\partial_T$. We evolve the horizon derivatives with \eqref{eq:transport} and check $J_2$ by applying this differential operator twice to the numerical solution. The two initial velocity profiles are
\[
 P_g=[4X(1-X)]^5e^{-25(X-0.45)^2},\qquad
 P_e=\begin{cases} e^{1-1/(1-z_p^2)},& |z_p|<1,\\0,&\text{otherwise},\end{cases}
 \quad z_p=(X-0.45)/0.32 .
\]
We prescribe zero displacement and excite one component at a time. The electromagnetic pulse vanishes outside $0.13<X<0.77$. At $\gamma_A=\frac12\log(17/5)$ we instead set $\Psi|_{T=0}=uX^2(1-X)^6/2$ and $\partial_T\Psi|_{T=0}=0$. The evolution equation gives $\partial_T^2\Psi|_{T=0}=O(X^2)$ and $\partial_T^3\Psi|_{T=0}=O(X)$. Since $p=O(X)$, conversion to fixed $v$ leaves the quadratic and cubic coefficients unchanged. Thus $J_0(0)=J_1(0)=0$, $J_2(0)=u$ and $J_3(0)=-18u$, giving $\mathcal H_2=1$.

For \eqref{eq:outer} we solve a separate static boundary problem in $t_*=\log[X/(1-X)]$ on $[-L,L]$. At the left end impose $\partial_{t_*}Z=(\sqrt{I/4+U_0/d}-I/2)Z$ and at the right impose $\partial_{t_*}Z=0$, both to leading order. We extract $A=X^{1-h}u^TZ$ at the left end. Increasing $L$ from 19 to 24 changes the six predictions by less than $10^{-6}$ in relative terms.

\begin{table}[ht]\centering
\begin{tabular}{rrrrrr}\toprule
$\gamma$&$2-h$&$p_g$&$p_e$&$u_g C_g$&$u_g C_e$\\\midrule
0&$-0.78133$&$-0.77631$&---&---&---\\
$\gamma_A$&0&$-0.00007$&---&---&---\\
1&0.38992&0.38775&0.38779&$-1.97555$&$-4.46941$\\
1.5&0.71038&0.70795&0.70801&$-1.60219$&$-3.92189$\\
2&0.87628&0.87597&0.87603&$-1.16835$&$-2.94603$\\\bottomrule
\end{tabular}
\caption{Tidal powers $p=\log_2|\mathcal T_1(12800)/\mathcal T_1(6400)|$ at $N=360$. The subscripts $g,e$ denote the initially excited component. The critical entry in the $p_g$ column uses the charge-carrying displacement instead. The last two columns are predictions from the static problem without a fit to the evolution. The Maxwell and critical rows lie outside the matching range $1<h<2$.}\label{tab:tidal}
\end{table}
\begin{figure}[ht]\centering
\includegraphics[width=\linewidth]{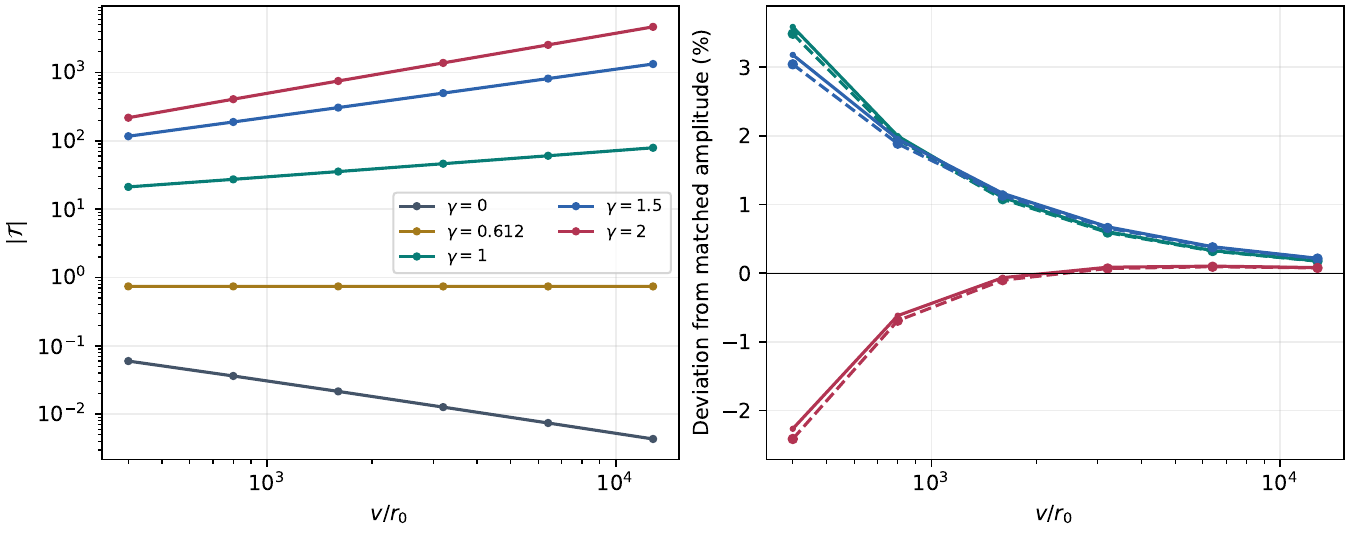}
\caption{Left: angular tidal response for the first data family in table~\ref{tab:tidal}, with separate charge-carrying data at the threshold. Right: $100[\mathcal T_1/(u_g C v^{2-h})-1]$ for $\gamma=1,1.5,2$ in the same colours. Solid and dashed curves denote gravitational and electromagnetic pulses, respectively.}\label{fig:tidal}
\end{figure}

At $v=12800$ the six growing signals differ from \eqref{eq:matchedtidal} by at most $0.22\%$. Increasing $N$ from 260 to 360 changes the transported tidal values by less than $5\times10^{-6}$ in relative terms. At $N=360$ the independent differentiation of $J_2$ changes the reconstructed values by less than $0.05\%$ for the growing signals and by $0.44\%$ for the decaying Maxwell control.

At the critical coupling the tidal signal levels off while the next transverse derivative grows. The initial value $u^TJ_3(0)=-18$ contributes a finite offset to $u^TJ_3/v$, which equals $-0.91310$ at $v=12800$. The slope between $v=6400$ and $12800$ is $-0.90969$, close to the transport prediction $-10/11$ for decaying lower derivatives.

Above the threshold even a purely electromagnetic pulse initially separated from the horizon produces growing gravitational tidal curvature. The two pulses give nearly identical powers at each coupling but different amplitudes, as expected from the dependence of $A$ on the initial data. These are linear responses. For any fixed perturbation amplitude, the calculation ceases to predict the subsequent evolution once the tidal perturbation becomes comparable to the background curvature.

\section{Discussion and conclusions}\label{sec:conclusion}
On the near-extremal geometry studied by Dias, Reall and Santos \cite{Dias}, the damping time of the slow axial quadrupole at $\gamma=4$ is about 72 times that of the Maxwell reference mode. The respective damping ratios are $0.0283$ and $2.04$ (table~\ref{tab:benchmark}). The blueshift at the Cauchy horizon is identical in the two calculations. We held $M$, $\Lambda$ and the screened charge $q$ fixed, adjusting the electric flux $Q=qe^{\gamma/2}$. A minimally coupled neutral scalar \cite{Siahaan} would obey the same wave equation on both backgrounds.

The distinction lies in the magnetic response. Although $P=0$ on the electric background, $\mathcal L_{PP}$ enters the axial equations. A related effect appears in the static tidal response of Euler--Heisenberg black holes \cite{BecarEH}. Jiang and Tan \cite{JiangTan} studied how coupling a scalar to the electromagnetic field affects Cauchy-horizon regularity. Here the effect arises within the gravitational and electromagnetic fields themselves. In Maxwell-normalized variables, the energy cost of a radial magnetic fluctuation falls by a factor $e^{-2\gamma}$ while the polar spectrum remains unchanged.

Purely damped modes also occur in Einstein--Maxwell theory \cite{Dias,StuchlikZhidenko}. In ModMax theory a mode can become arbitrarily long lived at fixed horizon radii. For each fixed axial $\ell\ge2$, a bounded zero-frequency resonance of the limiting operator sets the leading damping rate $C_\ell e^{-2\gamma}$ in \eqref{slope}. Appendix~\ref{app:profile} extends this mechanism to nonconstant magnetic response profiles.

The crucial step for strong cosmic censorship is to follow this radiation into the interior. An exterior mode can drop out of the blueshifted branch, as happens for prograde scalar modes of rotating BTZ black holes \cite{BTZ}. Miguel \cite{Miguel} tested for such cancellations by comparing interior and exterior frequencies in Einstein--Maxwell theory. For the slow ModMax pole, the sign of the interior integral in \eqref{noncancel} rules out cancellation at sufficiently strong coupling on each fixed charged subextremal background. For $\beta_{\rm slow}<1/2$ the radiation decays too slowly to offset the blueshift. This single pole then obstructs a joint $H^1_{\rm loc}\times L^2_{\rm loc}$ extension for generic smooth data in the radiative class of section~\ref{sec:regularity}. Duality carries the result over to the corresponding dyonic perturbations. No assumption about the slowest mode of the full spectrum is needed. The argument is linear. Establishing whether mass inflation follows would require a nonlinear evolution of the coupled fields, analogous to the Einstein--Maxwell--scalar calculations of \cite{Luna,LunaAddendum}.

Two distinct coupling scales emerge near extremality. At fixed $y$, matching predicts that the crossing of $\beta_{\rm slow}=1/2$ recedes as $\gamma_\times\sim-\tfrac12\log\delta_c$. The fixed-geometry result gives no uniform threshold in this limit. On the exactly degenerate event horizon, where $\beta_\omega$ is undefined, a second-derivative Aretakis charge is conserved at a finite coupling $\gamma_A$. For $\ell=2$, $\gamma_A$ tends to zero in the asymptotically flat limit, consistent with the quadrupole conservation law of extreme Reissner--Nordstr\"om \cite{LMRT}.

For $\gamma>\gamma_A$ the light conformal weight drops below two. Near-horizon scaling \cite{GZ} then predicts growth already in the second transverse derivative, precisely the derivative that enters the angular tidal curvature in \eqref{eq:tidal}. Matching to the exterior fixes the coefficient of $v^{2-h_-}$ from the initial pulse. For all six growing responses in table~\ref{tab:tidal}, the predicted amplitudes agree with the time evolution to within $0.22\%$ at the last crossing time. In particular, a purely electromagnetic pulse initially separated from the horizon produces a gravitational tidal field that grows with the crossing time of successive infallers.

\section*{Declaration of AI-assisted technology}
ChatGPT and Claude were used in developing and drafting this work, including analytical exploration, numerical implementation, review and language editing. The author bears responsibility for the scientific content of the final manuscript.

\section*{Numerical methods and data}
The calculations use only the equations and parameters given here. The accompanying Python programs generate the tables and figures without external datasets.
\appendix
\section{Quadratic axial action and Maxwell check}\label{app:master}
On the two-dimensional orbit space $(g_{ab},\varepsilon^{ab})$, normalize a real divergence-free vector harmonic $X_A$ to unit squared norm on the unit sphere, so that its symmetrized derivative has squared integral $a/2$. In Regge--Wheeler gauge set $h_{aA}=r^2 k_a X_A$, $\delta\widehat A_A=w X_A$, $\phi=2w$ and $E_k=\varepsilon^{ab}\nabla_a k_b$. The Einstein--Hilbert terms are $r^4 E_k^2/2-ar^2 k_a k^a/2$, obtained by expanding in the shifted angular coframe $dy^A+k_aX^A dx^a$. Second-order metric completions proportional to the background equations do not contribute. The electric field satisfies $r^2\widehat F^{ab}=\pm q\varepsilon^{ab}$. Its cross term with the axial fluctuation gives $2q\phi E_k$ after integration by parts and choice of orientation. Using \eqref{eq:constitutive} for the angular magnetic term, the quadratic action (up to a common factor and boundary terms) is
\begin{equation}
I^{(2)}=\int d^2x\sqrt{-g_2}\left[
\frac{r^4}2 E_k^2+2q\phi E_k-\frac{a r^2}2 k_a k^a
-\frac12\nabla_a\phi\nabla^a\phi-\frac{\epsilon j}{2r^2}\phi^2\right].
\label{eq:quad}
\end{equation}
Replace the first two terms by $\chi E_k-(\chi-2q\phi)^2/(2r^4)$. Eliminating $\chi$ recovers \eqref{eq:quad}, while eliminating $k_a$ via $ar^2 k^b=-\varepsilon^{ab}\partial_a\chi$ gives the reduced kinetic term $-(\nabla\chi)^2/(2ar^2)$. For $a>0$, set $\chi=\sqrt a\,r\psi_g$ and $\phi=\psi_e$ (a common constant rescaling gives the normalization of section~\ref{sec:regularity}). In exterior tortoise coordinates,
\begin{equation}
I^{(2)}=\frac12\int dt\,dx\left[
|\partial_t\Psi|^2-|D\Psi|^2-\frac f{r^2}
\left(\left|\sqrt a\,\psi_g-\frac{2q}{r}\psi_e\right|^2+\epsilon j|\psi_e|^2\right)\right].
\end{equation}
Its variation gives \eqref{eq:master} with the factorization \eqref{eq:energy}. At $a=0$ the constraint instead fixes the dipole angular-momentum integration constant.

For an independent check use the electric NLED conventions of \cite{DaghighGreen}, $F=-S$, $L=-\mathcal L$ and $S_0=Q^2e^{-2\gamma}/(2r^4)$. At $P=0$, $L_F=e^\gamma$, $L_{FF}=L_{FF_*}=0$ and $L_{F_*F_*}=-\sinh\gamma/S_0$. In their notation the radial charge function is $Q_{\rm DG}(r)=Q/L_F$, where $Q$ is our conserved flux. The charge term is $Q^2/(r^2 L_F)=q^2/r^2$ and the angular electromagnetic coefficient is
\begin{equation}
1+\frac{Q^2 L_{F_*F_*}}{r^4 L_F^3}
=1-2e^{-\gamma}\sinh\gamma=e^{-2\gamma}.
\end{equation}
The constancy of $L_F$ removes its radial derivative terms. Symmetric normalization then yields \eqref{eq:master}, including the electromagnetic constraint term $4q^2/r^2$. The magnetic equations of \cite{Nomura} agree after duality exchange. The test-Maxwell potential $fj/r^2$ of \cite{MMtest} omits both the constitutive correction and the metric constraint. At $\epsilon=1$, $B=(j+4q^2/r^2)I+r^{-1}K$ with
\begin{equation}
K=\begin{pmatrix}-6M&-2q\sqrt a\\-2q\sqrt a&0\end{pmatrix}.
\end{equation}
Its eigenvalues $-3M\pm\sqrt{9M^2+4q^2a}$ reproduce \eqref{eq:maxwell} for any allowed $\Lambda$.

\section{Outgoing matching, excitation and local regularity}\label{app:residue}
Let $J_L,J_R$ be the two exterior matrix solutions normalized by \eqref{eq:bc}. Their connection matrix at any finite matching point is
\begin{equation}
\mathcal M(\omega,\epsilon)=
\begin{pmatrix}
J_L(x_m)&-J_R(x_m)\\
J_L'(x_m)&-J_R'(x_m)
\end{pmatrix}.
\label{eq:matching}
\end{equation}
Its determinant is independent of $x_m$ and vanishes at the quasinormal frequencies away from Frobenius normalization singularities. The simple horizons have nonvanishing recursion denominators near $(\omega,\epsilon)=(0,0)$ at every positive integer order (appendix~\ref{app:numerics}). Hence the normalized solutions are holomorphic there, with the bounded, no-logarithm solutions selected at zero. Section~\ref{sec:slow} proves that $\mathcal M(0,0)$ has rank three and that the frequency zero is simple.

For compactly supported smooth exterior data $g=\Psi|_{t=0}$ and $k=\partial_t\Psi|_{t=0}$, the retarded transform satisfies
\begin{equation}
(H_\epsilon-\omega^2)\widetilde\Psi(\omega,x)=k-i\omega g,
\qquad
\widetilde\Psi=\int_0^\infty e^{i\omega t}\Psi(t,x)dt
\end{equation}
for $\operatorname{Im}\omega>0$. At the simple slow pole the continued, compactly localized resolvent has rank-one residue with nonzero dual factor. A compact velocity datum can pair nontrivially with it. For fixed compact supports permitting this pairing, nonexcitation is a proper closed linear subspace. The data are the constrained radiative master degrees of freedom, with stationary parameter changes excluded.

Use the retarded continuation of these exterior data through the event horizon, and allow additional smooth interior master data of compact Killing-coordinate support on a spacelike constant-$r$ surface with $r_-<r<r_+$. Their Fourier transforms (including normal derivatives) are entire. The inverse local matching matrix at the Cauchy horizon is holomorphic away from $\omega=0$ and isolated recursion singularities, since the Wronskian of its two matrix bases reduces to $2i\omega I$ up to sign. For sufficiently small positive $\epsilon$, $0<-\mathrm{Im}\,\omega_{\rm slow}<\min_i\kappa_i/2$, with $i\in\{+,c,-\}$. Independent interior data therefore cannot cancel the exterior residue, whose incoming coefficient is multiplied by the nonzero $A$ of \eqref{noncancel}.

To control the rest of the solution, factor $J_L=e^{-i\omega x}m_L$ and write
\begin{equation}
m_L(x)=I+\int_{-\infty}^{x}
\frac{e^{2i\omega(x-s)}-1}{2i\omega}\,V_\epsilon(s)m_L(s)\,ds.
\end{equation}
The right basis has the reversed half-line integral. Since $V_\epsilon=O(e^{2\kappa_+x})$ on the left and $O(e^{-2\kappa_cx})$ on the right, the integrals converge on compact $x$ intervals in each closed strip $|\mathrm{Im}\,\omega|\le\eta<\min_i\kappa_i$. At large $|\mathrm{Re}\,\omega|$ the integral operators truncated at $x_m$ are $O(|\omega|^{-1})$ in norm, uniformly for $0\le\epsilon\le1$. Thus $m_{L,R}=I+O(|\omega|^{-1})$ with bounded first derivatives, and their matching Wronskian has leading factor $2i\omega I$. Only finitely many exterior poles occur in such a strip away from normalization singularities. The same estimates in the interior give Cauchy-horizon regular factors $I+O(e^{-2\kappa_-x}/|\omega|)$ at large frequency, with first derivatives $O(e^{-2\kappa_-x})$. At zero frequency each interior connection coefficient is at worst a holomorphic Wronskian divided by $2i\omega$. For fixed $\epsilon>0$ the exterior resolvent is regular there by \eqref{eq:energy}. The incoming time derivative removes the possible constant term, and the residues of the two undifferentiated radial corrections cancel because the zero-frequency bases agree.

Smooth compact data yield rapidly decaying frequency integrals against the Jost solutions at finite radius by repeated integrations by parts, using the wave equation with $H_\epsilon$ acting on compact data. The corresponding scattering factors have polynomial bounds from the preceding estimates. Displacing the retarded contour to a pole-free line $\mathrm{Im}\,\omega=-\eta$, with $-\mathrm{Im}\,\omega_{\rm slow}<\eta<\min_i\kappa_i/2$, crosses finitely many poles, including the slow pole. The incoming remainder and its $v$ derivative are $O(e^{-\eta v})$. The leading outgoing term depends only on $u$; its differentiated radial corrections gain $e^{-\kappa_-v}$, uniformly on compact $u$ intervals. Indeed $r-r_-=c_-(u)e^{-\kappa_-v}[1+O(e^{-\kappa_-v})]$, with $c_-(u)>0$ bounded above and below there. Regular Frobenius factors at the nonzero slow pole then give the incoming residue $e^{-i\omega_{\rm slow}v}[A+O(r-r_-)]$, with the outgoing factor obtained using $u$ and $A_{\rm out}$. After the projection and differentiation of section~\ref{sec:regularity}, all radial corrections are holomorphic in the transform at the slow frequency. Neither distinct poles (including finite polynomial factors from higher-order poles) nor the displaced integral can remove its residue. The weighted $L^2$ contradiction in section~\ref{sec:regularity} thus applies to these data without a complete resonance expansion. All estimates are at fixed multipole and simple, separated horizons.

\section{Radial matching and spectral resolution}\label{app:numerics}
With $\lambda=i\omega$, extract $e^{s\lambda x}$, $s=\pm1$, from the radial field. The regular amplitude solves
\begin{equation}
fY''+(f'+2s\lambda)Y'-\frac{B}{r^2}Y=0,
\label{eq:frob}
\end{equation}
where primes now denote $d/dr$. Use $s=-1$ at $r_+$, $s=+1$ at $r_c$, and both signs at $r_-$. With $Y(r_i)=I$, the first derivative is
\begin{equation}
Y'(r_i)=\frac{B(r_i)}{r_i^2\,[f'(r_i)+2s\lambda]}.
\end{equation}
The order-$n$ recursion denominators are $n[n f'(r_i)+2s\lambda]$. At a matching point with $x=0$, the columns of \eqref{eq:matching} are assembled from $(Y,fY'+s\lambda Y)^T$. The same procedure constructs the two interior coefficients, whose separation becomes ill-conditioned as $\lambda\to0$.

For collocation let $z_{\rm col}=2(r-r_+)/(r_c-r_+)-1$, $H_{\rm col}=f/[(r-r_+)(r_c-r)]$ and $\Psi=e^{\lambda\theta}Y$ with $\theta'=z_{\rm col}/f$. This factors both radiation conditions and gives
\begin{equation}
fY''+(f'+2\lambda z_{\rm col})Y'
+\left(\lambda z_{\rm col}'-\frac{4\lambda^2}{(r_c-r_+)^2 H_{\rm col}}-\frac{B}{r^2}\right)Y=0 .
\end{equation}
Chebyshev--Lobatto discretization, including the $f\to0$ endpoint equations, yields a quadratic pencil in $\lambda$ solved by a linear companion system. For narrow cold throats use $\xi_i=(1+\cos(\pi i/N))/2$ and
\begin{equation}
r=r_++(r_c-r_+)\frac{\xi}{K+(1-K)\xi},\qquad K=\max\left(1,\sqrt{\frac{r_c-r_+}{r_+-r_-}}\right).
\end{equation}
Transform both derivative matrices by the chain rule, including the derivative of the Jacobian for the second derivative.

The survey compares $N=48,68$ and retains finite roots with $-\mathrm{Im}\,\omega>10^{-11}$ and root distance below $2\times10^{-5}\max(-\mathrm{Im}\,\omega,\kappa_+,\kappa_c,10^{-10})$ in units $r_+=1$. Benchmark curves use $N=75,105$ and a ten-times tighter tolerance factor. Double-precision matching uses Frobenius orders 18 and 24, starting at fractions 0.015 and 0.008 of the distance to the nearest singularity or matching point, and DOP853 relative tolerances $2\times10^{-12}$ and $2$--$3\times10^{-13}$ (absolute tolerances $2\times10^{-13}$ and $2$--$3\times10^{-14}$).

For multiprecision matching the Taylor step is at most 0.3 of the nearest-singularity distance. The usual calculations use 42 or 48 decimal digits and Taylor orders 38--60, including the benchmark refinement from 40 to 54. Near a cold Frobenius singularity we use 65 digits and orders 68 and 80 (section~\ref{sec:cold}). The cold scans give normalized determinant residuals below $10^{-35}$ at order 60; a residual alone is not a certified frequency error. The minima refer only to retained roots with $1\le\ell\le4$ in both parities. The sufficient obstruction uses the directly transmitted slow poles, independently of spectral completeness.

\section{Which part of the constitutive law is essential?}\label{app:profile}
In Maxwell-normalized variables take a parity-even family near the background electric interval $S=q^2/(2r^4)>0$, $r_-\le r\le r_c$, with a dimensionless positive real analytic function $w$,
\[
 {\cal L}_\xi(S,P)=S+\frac{1-\xi w(S)}{4S}P^2+O(P^4),\qquad 0<\xi\max w\le1 .
\]
Here $\xi$ is dimensionless, any scale in $w$ is fixed, and the higher terms are regular on the interval. The background and polar quadratic action are Maxwell's. As in section~\ref{sec:model}, the axial magnetic coefficient is $\xi W(r)$, where $W(r)=w(q^2/(2r^4))$; it multiplies an angular term, so no $w'$ terms occur. The exterior quadratic form is positive for $\xi>0$, with the same bounded zero-frequency resonance at $\xi=0$. ModMax is recovered at quadratic order by $W=1$, $\xi=\epsilon$.

The exterior and interior Wronskian identities give
\[
 C_\ell[W]=\frac{j\int_{r_+}^{r_c} W(r)\,dr/r^2}{\|u_+\|^2+\|u_c\|^2},
 \qquad
 u_-^TA_0[W]=\frac12\left(\|u_-\|^2+\|u_+\|^2+
 \frac{j}{C_\ell[W]}\int_{r_-}^{r_+}\frac{W(r)}{r^2}\,dr\right).
\]
Consequently $\omega=-i\xi C_\ell[W]+O(\xi^2)$, $\min W\le C_\ell[W]/C_\ell\le\max W$ and $u_-^TA_0[W]>0$. For instance, $w(S)=1+\nu S/S_*$, with $\nu\ge0$ and $S_*>0$, adds $\nu q^2(r_+^{-5}-r_c^{-5})/(10S_*)$ to the exterior integral, with dimensions of inverse length. This criterion assumes a nonzero electric background; it does not require global regularity at $S=0$ or electromagnetic duality of the extended theory.

\setlength{\bibsep}{4pt}

\end{document}